\documentclass[pdflatex,sn-mathphys-num]{sn-jnl} 
\usepackage{graphicx}%
\usepackage{multirow}%
\usepackage{amsmath,amssymb,amsfonts}%
\usepackage{amsthm}%
\usepackage{mathrsfs}%
\usepackage[title]{appendix}%
\usepackage{xcolor}%
\usepackage{textcomp}%
\usepackage{manyfoot}%
\usepackage{booktabs}%
\usepackage{algorithm}%
\usepackage{multirow}
\usepackage{algorithmicx}%
\usepackage{algpseudocode}%
\usepackage{listings}%
\usepackage{caption}
\usepackage[most]{tcolorbox}

\usepackage{graphicx}
\usepackage{booktabs}
\usepackage{multirow}
\usepackage{rotating}
\usepackage{xcolor}

\newcommand{\threatemoji}[1]{%
  \raisebox{-0.2ex}{%
    \includegraphics[height=1em]{emoji/#1.png}%
  }%
}

\providecommand{\botrule}{\bottomrule}

\theoremstyle{thmstyleone}%

\theoremstyle{thmstyletwo}%

\theoremstyle{thmstylethree}%

\begin{document}

\title[Article Title]{Inside the Hive Mind: Mining Reddit Discussions to
Characterize Public Perception of Cybersecurity}

\author*[1]{\fnm{S M Mahedy} \sur{Hasan}}\email{smmahedyhasan@isu.edu}
\author[1]{\fnm{Minhaz F.} \sur{Zibran}}\email{zibran@isu.edu}
\affil*[1]{\orgdiv{Computer Science}, \orgname{Idaho State University}, \orgaddress{\city{Pocatello}, \postcode{83201}, \state{Idaho}, \country{USA}}}

\abstract{Cybersecurity has become an increasingly important global concern as individuals rely more heavily on online systems for communication, education, business, and daily activities. At the same time, the growing prevalence of cyber threats, including phishing, ransomware, privacy breaches, AI-driven attacks, and deepfake scams, has significantly influenced public discussions surrounding digital security. Social media platforms, particularly Reddit, provide an important space where users share their experiences, concerns, opinions, and reactions regarding cybersecurity-related issues. In this study, we conduct a large-scale empirical analysis of cybersecurity-related discussions on Reddit between 2020 and 2025 to characterize public perceptions and emotional responses toward cybersecurity. We collect and analyze 185,049 Reddit comments from 14 cybersecurity-related subreddits using a keyword-based data collection strategy. To identify major discussion themes, we apply BERTopic topic modeling, while VADER and DistilBERT-based models are utilized for sentiment and emotion analysis, respectively. Our findings reveal that discussions are primarily centered around password security, phishing, fraud, ransomware, privacy protection, compliance, and emerging AI-driven cybersecurity threats. The results further show that cybersecurity discussions are highly polarized, with most comments expressing either positive or negative sentiment, while emotions such as joy, anger, sadness, and fear dominate the discussions. Additionally, temporal analysis reveals how cybersecurity-related discussion topics, sentiments, and emotions change and evolve across the 2020–2025 period. Overall, this research provides valuable insights into how online communities perceive and respond to cybersecurity-related issues in their everyday digital interactions.}


\maketitle

\section{Introduction}
\label{introduction}
Cybersecurity is no longer an issue that only tech-savvy individuals care about; it is now a concern that an increasing number of everyday users are currently facing. As online systems become an essential part of our daily activities, i.e., education, work, business, and communication, the concern about online safety is increasing with it~\cite{covid_phishing_2020}. Meanwhile, online security breaches like phishing, ransomware, large-scale data breaches, and scams involving deepfakes have become increasingly prevalent~\cite{pedersen2025deepfake}. This raises an important question: \textbf{How do people understand, discuss, and respond to cybersecurity-related issues in their everyday online interactions?}

One platform where people generally share their views on these issues is through social media. Social media sites, i.e., \textit{Reddit, Facebook, Pinterest, X, and Threads}, are some of the most common sites where people discuss their everyday experiences and technical challenges. Among these, \textit{Reddit} is one of the most popular platforms as it plays a distinctive role due to its topic-focused communities and its ability to bring together users with diverse levels of technical expertise, ranging from everyday users to top security professionals~\cite{reddithistory2021}. Previous studies have shown that \textit{Reddit} is an essential platform to get insight into the views people have about different issues related to technology, privacy, security, mental health, and challenges in science, technology, engineering, and math (STEM) fields~\cite{jacobs2020womenstem, parsons2023privacy, inamdar2023stress, lee2024teacherschatgpt, koonchanok2024publicattitudes}.

Although research on \textit{Reddit} discussions on different topics has been increasing nowadays, cybersecurity-related discussions among social media users remain limited, where people share their experiences with cybersecurity, ask questions, and share their views on the recent incidents that have occurred~\cite{redditimpact2022}. Previous studies~\cite{thapa2022sentimentanalysis, achuthan2025publicsentiment} analyzed cybersecurity-related discourse from posts, comments, and news articles. 

\textcolor{red}{Building on these studies, we derive topics directly from
comments to examine the issues users discuss and the
sentiments and emotions they express within discussion threads. In this study, we collect \textit{Reddit} users' discussion comments from cybersecurity-related posts from 14 different subreddits.} In our analysis, we focus on the comments, as they typically contain recurring themes and offer insights into how people respond to cybersecurity-related discussions. Compared to posts, comments often include personal experiences, opinions, explanations, and disagreements, making them particularly valuable for this study. On the other hand, in \textit {Reddit}, posts often contain prompts, questions, news articles, and links with limited textual depth~\cite{chandrasekharan2017reddit, herring2013trolling}. Previous studies also showed that discussions, sentiments, and emotions are more clearly conveyed in conversations and replies where users engage in back-and-forth interactions and respond directly to one another, thus making comment-level data particularly suitable for such analysis~\cite{giachanou2016sentiment, mohammad2013emotion}.

In this research, we particularly focus on the period from 2020 to 2025 to explore how discussions, sentiments, and emotions around cybersecurity evolved on \textit{Reddit}, for several key reasons. Firstly, the COVID-19 pandemic, which first emerged at the end of 2019, forced everything, i.e., education, work, business, and daily activities, to be held online. This massive transition significantly increased people's reliance on online systems, thus exposing individuals to a greater range of cyber threats~\cite{westrupp2022parenting}. Then, the rapid technological advancements introduced newer types of cyber risks, i.e., AI-generated phishing, deepfakes, and automated scam threats that many users were unprepared to deal with~\cite{katta2024}. Additionally, high-profile cyber incidents, which are mostly reported in the media, also influenced people’s understanding of cybersecurity issues~\cite{achuthan2025publicsentiment}.

Understanding public perceptions of cybersecurity is crucial for both research and practical purposes. This helps us gain insight into the types of issues that attract the most attention, the sentiments and emotional responses they trigger, and any shifts in these discussions. By analyzing these changes, we can deepen our understanding of public concerns and the issues that generate the most attention. We can also understand how people naturally discuss about cybersecurity in their everyday online interactions, allowing us to develop more effective awareness campaigns and provide guidance that truly resonates with individuals. Therefore, to the best of our knowledge, we conduct a first large-scale analysis of cybersecurity-related discussions on \textit{Reddit} from 2020 to 2025 and address the following research questions (RQ):
\\
\textbf{RQ1:} What are the main discussion themes that characterize cybersecurity-related discussions on Reddit between 2020 and 2025?
\\
\textbf{RQ2:} What are the dominant sentiments in cybersecurity-related discussions on Reddit, and how are they distributed across different cybersecurity topics?
\\
\textbf{RQ3:} What emotions are most commonly expressed in cybersecurity-related discussions on Reddit, and how are they distributed across various cybersecurity topics?
\\
\textbf{RQ4:} How do discussion themes, sentiments, and emotions in cybersecurity-related discussions evolve over time?

\textcolor{red}{To answer these RQs, we analyze 185,049 comments
from 14 subreddits during 2020--2025. We examine the sentiments and emotions expressed within these comment-derived topics and how these patterns change over time. Our contribution lies in this comment-focused analysis, broader subreddit
coverage, and coverage through 2025. We use BERTopic for topic modeling, VADER for sentiment analysis, and DistilBERT-base-uncased-emotion for emotion classification. The main contributions of this work are as follows:}

\begin{itemize}
\color{red}

    \item We construct a dataset of 185,049
    cybersecurity-related Reddit comments from
    14 subreddits over 2020--2025. The dataset
    supports a comment-focused study of
    cybersecurity discussions across multiple communities during the study period.

    \item We identify the main discussion topics
    and examine the sentiments and emotions
    expressed within each topic. This analysis
    shows how users respond to different
    cybersecurity issues.

    \item We examine how discussion topics,
    sentiments, and emotions change over
    2020--2025. We assess differences across
    years and measure annual changes and
    longer-term trends in sentiment and
    emotion categories.

    \item We evaluate automated sentiment and
    emotion classification against manual
    annotations. We also examine how the
    predicted distributions and selected
    comment labels change when punctuation,
    emojis, and capitalization are retained
    in the comment texts.
\end{itemize}

The remainder of this paper is organized as follows. Section~\ref{lit_rev} presents the literature review and discusses existing studies related to the research topic. Section~\ref{methodology} describes the research methodology, including the data collection, preprocessing, and analysis procedures adopted in this study. Section~\ref{results} presents and analyzes the experimental results. Section~\ref{threats} discusses the threats to validity associated with this work. Finally, Section~\ref{conclusion} concludes the paper and outlines potential directions for future research.
\section{Literature Review}
\label{lit_rev}
Social media platforms, particularly \textit{Reddit}, have become essential spaces for studying public discourse on various topics. For instance, Papadimitriou et al.~\cite{papadimitriou2024} developed a deep learning (DL)-based framework for sentiment analysis on \textit{Reddit} and \textit{Twitter} data, focusing on users' emotional responses to online discussions. Their findings demonstrated that these platforms contain significant data that can be leveraged to analyze emotions, suggesting that social media can reveal subtle emotional patterns in users' discourse. They emphasize that discussions on Reddit can uncover important insights about users' emotional responses, which are critical for understanding cybersecurity-related conversations.

Similarly, Quader et al.~\cite{quader2023} used \textit{Reddit} data to examine the mental health of users, proposed an ML model combining BERT and LSTM to detect depressive language in posts. Though their study primarily focused on mental health, it highlighted how users on online platforms, such as \textit{Reddit}, openly share personal experiences, including their concerns about digital threats. This finding underscores the potential of \textit{Reddit} discussions in providing insights into cybersecurity-related concerns, as users are likely to express their worries without hesitation.

In contrast to these studies, Madhurima et al.~\cite{madhurima2024} focused on detecting abusive language on \textit{Reddit} using ML techniques, while Niu et al.~\cite{niu2024} analyzed how users unintentionally share sensitive personal information on social media. Katta et al.~\cite{katta2024} studied users' perceptions and concerns regarding large language models (LLMs), particularly their ethical implications. Their research revealed that users have concerns about the ethical use of these models and their long-term impacts on daily life. Similarly, Ton et al.~\cite{ton2024} examined how people perceive AI as a threat to their workplace, demonstrating that public attitudes change over time, particularly following significant technological events or milestones.

Hidri et al.~\cite{hidri2025} used Latent Dirichlet Allocation (LDA) and VADER-based sentiment analysis to analyze discussions on digital transformation and Agile practices in the software development industry. Lloyd et al.~\cite{lloyd2025} explored how Reddit communities respond to AI-generated content, revealing that users are concerned about privacy and the potential leakage of sensitive information. These findings are particularly relevant for cybersecurity, as privacy concerns are central to the conversation around digital threats. However, their focus was on AI-generated content, not specifically on how users discuss cybersecurity threats.

Shariff et al.~\cite{shariff2022fake} developed an ML-based model to detect fake news and demonstrated that fake news spreads faster than original news in online discussions. Choi et al.~\cite{choi2024ics} also developed an ML model to detect cybersecurity threats, but focused on defensive strategies rather than analyzing users' perceptions of these threats. Tadesse et al.~\cite{tadesse2019depression} used natural language processing (NLP) to detect depressive language, while Westrupp et al.~\cite{westrupp2022parenting} focused on how parents struggle with child development using topic modeling. Several studies, such as~\cite{xu2024public, naing2024public, talafi2024public, choi2023exploring} analyzed how users discuss tools like \textit{ChatGPT, Gemini, Bard, and Claude}, finding that opinions on these tools are often mixed and that attitudes change over time. While these studies offer valuable insights into AI discussions, they do not directly address cybersecurity-related topics or analyze the changing nature of public discourse on these issues.

While the aforementioned studies provide important insights into online discussions about AI, mental health, and privacy, they do not systematically explore cybersecurity-related discussions over time. This gap is particularly important because cybersecurity threats have evolved rapidly in recent years, and understanding how these changes are perceived by the public is crucial for developing effective communication strategies. In contrast to previous works, this study focuses on cybersecurity-related discussions on Reddit between 2020 and 2025, providing a longitudinal analysis of how themes, sentiments, and emotional responses have evolved during this period.

\section{Research Methodology}
\label{methodology}
\begin{figure}[htbp]
    \centering
    \includegraphics[scale=0.72]{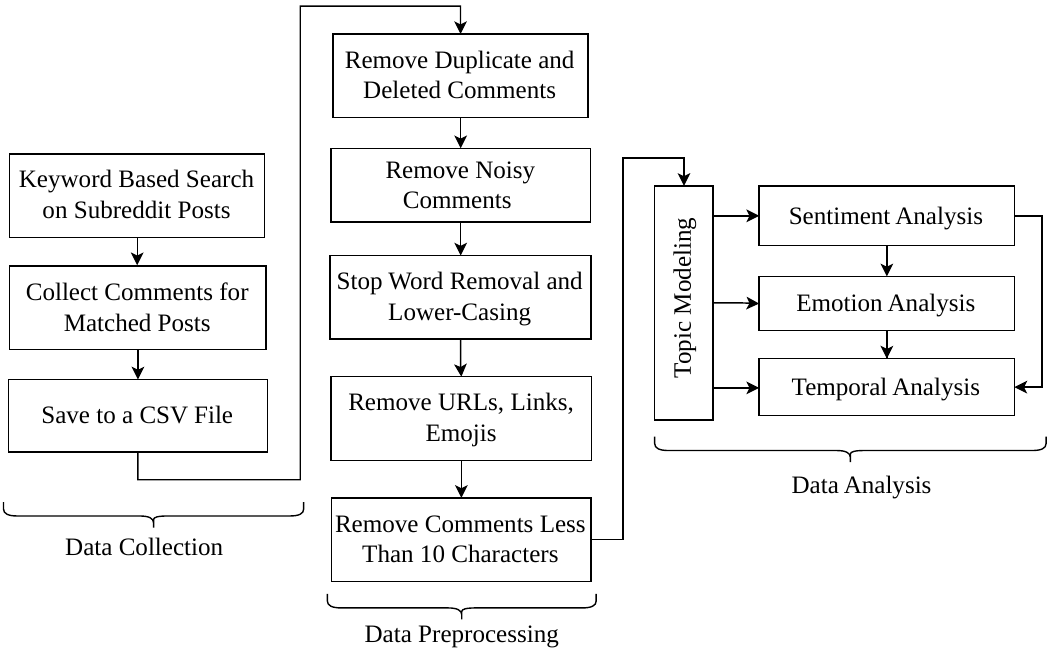}
    \vspace{0.3cm}
    \caption{Sequential Workflow of the Research Methodology}
    \label{fig:placeholder}
\end{figure}

Our methodological approach consists of three main stages: data collection, data preprocessing, and data analysis. Figure~\ref{fig:placeholder} presents the sequential workflow of this research. 

First, we collect cybersecurity-related discussions from 14 different subreddits over a six-year period from January 2020 to November 2025. Next, we preprocess the data to improve quality and ensure linguistic consistency. We then apply topic modeling to uncover the main themes present in the discussions, followed by sentiment and emotion analysis to capture users’ sentiment and emotional responses. Finally, we conduct temporal analysis to examine how discussion themes, sentiments, and emotions evolve over this time period. In addition, to ensure the reliability of automated sentiment and emotion predictions, we conduct a manual validation study using expert annotators and compare human-labeled annotations with model-generated labels.

\subsection{Data Collection Process}
\label{data_description}
We utilize the Reddit API through the Python Reddit API Wrapper (PRAW) to collect cybersecurity-related discussions from 14 different subreddits. To ensure the collected data is relevant to cybersecurity, a keyword-based search strategy is employed. A comprehensive set of cybersecurity-related keywords is selected and categorized into 9 distinct types. These categories encompass the most frequently discussed cybersecurity issues, i.e., malware, ransomware, network security, AI-driven threats, privacy concerns, social engineering, and critical areas of concern in the cybersecurity landscape~\cite{suryotrisongko2019review, kannelonning2023systematic, mantha2021cybersecurity, alqurashi2024data, kyrdoda2023cybersecurity}. The cybersecurity-related keywords are derived from the recent literature to cover both emerging threats, established concerns, and positive discussions surrounding new technologies in the field of cybersecurity~\cite{li2021comprehensive, mallick2024navigating, aslan2023comprehensive, kaur2022recent, al2025comprehensive, kaur2023artificial, patterson2023learning, gandal2023empirically, albahri2023cybersecurity}. The detailed keywords are presented in Table~\ref{tab:cybersecurity_keyword_categories}. 

For each subreddit, we retrieve posts that match one or more of these keywords and that are published between January 2020 and November 2025. For every matched post, we collect all the associated comments that match one or more of these keywords. \textcolor{red}{From those matched posts, we find a total of 186,854 comments that undergo preprocessing before final analysis}. Table~\ref{tab:reddit_dataset_summary} presents the list of subreddits along with the corresponding number of comments.

 \begin{table}[htbp]
 \centering
 \captionsetup{width=\linewidth}
 \caption{Number of Comments from Different Subreddits}
 \label{tab:reddit_dataset_summary}
 \begin{tabular}{lr}
 \hline
 \textbf{Subreddit Name} & \textbf{Number of Comments} \\ \hline
 r/sysadmin & 51,625 \\
 r/cybersecurity & 42,958 \\
 r/privacy & 27,567 \\
 r/technology & 20,670 \\
 r/scams & 14,167 \\
 r/personalfinance & 10,690 \\
 r/AskNetsec & 9,281 \\
 r/netsec & 4,163 \\
 r/AskReddit & 2,798 \\
 r/malware & 1,159 \\
 r/ComputerSecurity & 765 \\
 r/ethicalhacking & 531 \\
 r/ReverseEngineering & 407 \\
 r/infosec & 73 \\ \hline
 \textbf{Total} & \textbf{\textcolor{red}{186,854}} \\ \hline
 \end{tabular}
\end{table}

\begin{sidewaystable}[htbp]
\centering
\caption{Cybersecurity Keyword Categories Used for Filtering Relevant Discussions}
\label{tab:cybersecurity_keyword_categories}
\scriptsize
\begin{tabular*}{\textheight}{@{\extracolsep\fill}rp{2.5cm}p{14.0cm}@{}}
\toprule
\textbf{Type} & \textbf{Category} & \textbf{Keywords} \\
\midrule
1 & Malware, Ransomware, \newline and Threat Actors &
malware, ransomware, spyware, rootkit, botnet, trojan, worm, payload, keylogger, APT, threat actor, threat group, malicious code, polymorphic malware, reverse engineering, malware analysis, Indicators of Compromise (IOC), malicious payload, obfuscated code. \\
\midrule
2 & Exploits, Vulnerabilities, \newline 0-Days, CVEs &
exploit, zero-day, 0day, vulnerability, vulnerabilities, CVE, buffer overflow, remote code execution, RCE, privilege escalation, LPE, SQL injection, XSS, CSRF, SSRF, XML injection, command injection, sandbox escape, kernel exploit, deserialization attack, exploit development, exploit chain, proof of concept exploit, exploit PoC, security flaw, attack surface, attack vector, code execution vulnerability. \\
\midrule
3 & Pentesting, Offensive \newline Security, Red Team &
penetration testing, pentesting, pentest, bug bounty, red team, blue team, purple team, offensive security, OSINT, open-source intelligence, nmap, metasploit, burp suite, wireshark, ettercap, beef xss, payload generation, C2 server, command and control, reconnaissance, initial access, lateral movement, post exploitation, reverse shell, exploit toolkit, vulnerability research. \\
\midrule
4 & Security Incidents, \newline Data Breaches, IR \& SOC &
data breach, security breach, security incident, incident response, breach report, leaked data, data leak, database leak, password leak, credential leak, data exfiltration, exfiltration, account hacked, unauthorized access, access breach, forensics, digital forensics, memory forensics, SOC, security operations, SIEM, EDR, XDR, MDR, security alert, security monitoring, blue team alert, breach notification, security investigation, forensic analysis. \\
\midrule
5 & Authentication, Identity, \newline Access Security &
2FA, MFA, authentication bypass, password security, password manager, credential stuffing, identity theft, account takeover, ATO, OAuth, SSO, access control, privileged access, privilege escalation, IAM, identity access management, session hijacking, cookie theft, token theft. \\
\midrule
6 & Network, Cloud \& \newline Infrastructure Security &
firewall, IDS, IPS, intrusion detection, network intrusion, packet capture, packet sniffing, traffic analysis, man in the middle, MITM, DDoS, ddos attack, VPN security, proxy attack, cloud security, AWS security, Azure security, GCP security, kubernetes security, container security, docker escape, supply chain attack, software supply chain, zero trust, endpoint security, configuration security, zero trust security. \\
\midrule
7 & Privacy, Data Protection, \newline Policy \& Governance &
privacy, data protection, data security, GDPR, CCPA, SOC 2, compliance, security audit, security standards, security governance, security policy, cyber policy, cyber regulation, encryption, cryptography, privacy concern, privacy fear, privacy anxiety, dark web, dark web leak, surveillance, government surveillance, online tracking, personal data leak. \\
\midrule
8 & Human Factors, User \newline Perception, Social Engineering &
phishing, spear phishing, whaling, smishing, vishing, scam, social engineering, BEC, business email compromise, fraud, crypto scam, online scam, scam alert, hacked, my account hacked, data leaked, password leaked, identity fraud, security fear, security concern, unsafe online, cyber anxiety, security worry, privacy worry, data fear, scammed, phishing attempt. \\
\midrule
9 & AI Cybersecurity &
AI security, AI cyber attack, AI vulnerability, AI exploit, AI misuse, AI threat, AI hacking, LLM exploit, prompt injection, model poisoning, adversarial attack, deepfake, synthetic identity, AI phishing, AI scam, AI-generated scam, AI deepfake fraud. \\
\botrule
\end{tabular*}
\end{sidewaystable}
\subsection{Data Preprocessing}
To improve data quality and ensure linguistic consistency, we utilize several preprocessing steps. At first, we combine comments collected from different subreddits into a single CSV file and retain only the required fields for analysis, i.e., comment text and timestamp. Next, we remove the duplicate records and exclude comments that have already been deleted or removed by Reddit (i.e., \texttt{[deleted]} and \texttt{[removed]}). To reduce noise from very short and minimally informative messages, we filter out comments containing fewer than five words. 

Next, we normalize the textual content using a lightweight natural language preprocessing (NLP) pipeline commonly used in large-scale social media studies~\cite{manning1999foundations}. Specifically, we convert all text to lowercase and remove URLs, markdown-style links, punctuation, emojis, and other non-linguistic characters. Because these cleaning steps can substantially shorten some comments, we further exclude comments containing fewer than 10 characters after normalization~\cite{bird2009nltk}. After this final preprocessing step, the preprocessed dataset contains 185,049 comments.

\subsection{Topic Modeling}
We utilize BERTopic, a transformer-based topic modeling framework that integrates contextual embeddings with dimensionality reduction and density-based clustering~\cite{grootendorst2022bertopic} to identify discussion themes in cybersecurity-related discussions. Recent studies have also shown that BERTopic can capture semantic relationships in social media data to analyze online discourse and public discussions surrounding emerging technologies and complex societal issues~\cite{pham2025redditaiimpact, rejeb2025industry, wang2024identifying, jin2025research, janssens2025comparative, yuan2025unveiling}. The step-by-step process of BERTopic topic generation is given below as follows:
\subsubsection{Generating Dense Document Embeddings} \textcolor{red}{At first, a pre-trained sentence transformer model (\texttt{all-MiniLM-L6-v2}~\cite{allminilm2021}) is used to generate dense document embeddings from each \textit{Reddit} comment to capture the semantic meaning of the comments in a high-dimensional space~\cite{reimers2019sentencebert}. We use \texttt{all-MiniLM-L6-v2}, the default English embedding model in BERTopic~\cite{bertopic_embeddings}.}


\subsubsection{Dimensionality Reduction Using UMAP} Secondly, UMAP (Uniform Manifold Approximation and Projection) is utilized to map high-dimensional embeddings to a lower-dimensional space~\cite{mcinnes2018umap}. This preserves the local semantic relationships between the comments and ensures that semantically similar comments remain close together in the lower-dimensional space to optimize the efficiency of the subsequent clustering process.

\subsubsection{Clustering Comments Using HDBSCAN} Then, Hierarchical Density-Based Spatial Clustering of Applications with Noise (HDBSCAN) is applied to identify dense regions within the lower dimensional space to make groups of semantically similar comments into coherent topics.~\cite{campello2013density}. This clustering technique helps distinguish between core discussion topics and outliers (general discussion).

\subsubsection{Extracting Representative Keywords using c-TF-IDF} For each topic, class-based Term Frequency-Inverse Document Frequency (c-TF-IDF) is used to extract representative keywords. This method provides a clear and interpretable description of each topic by highlighting the most relevant and frequent terms associated with each group of comments.

To determine the optimal BERTopic configuration, we apply a systematic search-based tuning strategy. We utilize multiple combinations of UMAP and HDBSCAN parameters and present them in Table~\ref{tab:bertopic_params}. 

\begin{table}[htbp]
\centering
\caption{BERTopic Parameters Used in Our Work}
\label{tab:bertopic_params}
\begin{tabular}{@{}p{2cm}p{6cm}@{}}
\toprule
\textbf{Component} & \textbf{Parameter} \\
\midrule
\multirow{4}{2cm}{UMAP}
& \texttt{n\_neighbors = 30, 50, 75, 100;} \\
& \texttt{n\_components = 5;} \\
& \texttt{min\_dist = 0.05;} \\
& \texttt{metric = cosine} \\
\midrule
\multirow{3}{2cm}{HDBSCAN}
& \texttt{min\_cluster\_size = 150, 250, 404;} \\
& \texttt{min\_samples = 5;} \\
& \texttt{metric = euclidean;} \\
\botrule
\end{tabular}
\end{table}

For each configuration, we manually assess 50 representative comments and assess whether the topic keywords and comments accurately reflect the underlying discussion theme. \textcolor{red}{We compute the \(C_v\) topic coherence score to assess the semantic consistency of the representative keywords within each topic. The selected BERTopic configuration yields an overall coherence score of \(0.68\).} Since there is no universal threshold for topic coherence, we adopt a comparative approach. First, we manually evaluate the topic keywords and 50 discussion comments for each topic. Based on this, we select the optimal model by validating which parameter combination offers the best representation of the topic, its keywords, and the discussion comments. The chosen parameters (n\_neighbors=50, n\_components=5, min\_dist=0.05, min\_cluster\_size=404, min\_samples=5, metric=euclidean) yield a coherence score of 0.68 and generate 41 topics.

\subsection{Sentiment Analysis}
For sentiment analysis, we utilize the VADER SentimentIntensityAnalyzer, a rule-based sentiment analysis tool, which computes a sentiment score for each comment, ranging from -1.0 (strongly negative) to +1.0 (strongly positive). Previous studies have shown that VADER is well suited for sentiment analysis in social media data~\cite{isnan2023sentiment, abiola2023sentiment, mardjo2022hyvadrf, siek2024analysis, bharadwaj2024roberta, saoualih2024exploring} and reported to have an accuracy of 96.0\%~\cite{hutto2014vader}. At first, it assigns a sentiment score to each word in the text based on a pre-trained lexicon, where scores range from -1.0 (strongly negative) to +1.0 (strongly positive). Next, the sentiment scores for all words in the text are aggregated to produce a total sentiment score. This score is then normalized by dividing it by the total number of words in the text to ensure it falls within the range of -1.0 to +1.0. The resulting compound score provides a single value that represents the overall sentiment of the text, where a score close to +1.0 indicates a strongly positive sentiment, a score close to -1.0 indicates a strongly negative sentiment, and a score near 0.0 indicates neutral sentiment. \textcolor{red}{We use the compound-score thresholds documented by VADER~\cite{vader_thresholds}. We classify a comment as positive if its score is at least \(0.05\), negative if it is at most \(-0.05\), and neutral if it falls strictly between \(-0.05\) and \(0.05\).}


\subsection{Emotion Analysis}
For emotion analysis, we use the DistilBERT-base-uncased-emotion model, a transformer-based classifier designed to detect emotions in conversation text~\cite{sanh2019distilbert} and reported to have a high accuracy of 93.8\%~\cite{savanibhadresh}. It classifies each comment into one of six emotion categories: joy, anger, sadness, fear, surprise, and love. Similar transformer-based emotion classifiers have been successfully used in previous studies to analyze emotional expression in online discussions and social media platforms~\cite{mohammad2018emotion,nair2024evaluating}. 
For each comment, the model calculates a probability score for each of the six emotions and assigns the label with the highest probability as the dominant emotion. To analyze the emotional tone of cybersecurity-related discussions in greater detail, we compute the average intensity of each emotion across all comments. This method allows us to see which emotions dominate the conversations and how strongly they are expressed, even when the emotional cues are subtle or mixed with technical language.

\subsection{Manual Validation of Sentiment and Emotion Classification}

\textcolor{red}{To evaluate the reliability of the automated sentiment and emotion labels, we conduct manual validation. For sentiment validation, we randomly select 20 comments from each of the 14 subreddits leading to a total 280 comments. This ensures that every subreddit is represented. Similarly, for emotion validation, we also randomly select 20 comments from each of the 14 subreddits resulting in a total of 280 comments. We use comment IDs to match the selected comments to their DistilBERT predictions. Because we run DistilBERT only on comments that are either positive or negative, some randomly selected comments may have no predicted emotion. In those cases, we randomly select a replacement from the same subreddit that has a DistilBERT prediction. Two doctoral students with research experience in cybersecurity and software security independently annotate the comments. They assign one of three labels (i.e., positive, neutral, or negative) to each comment in the sentiment sample and one of six labels (i.e., joy, anger, sadness, fear, surprise, or love) to each comment in the emotion sample depending on which (if any) emotion appears dominant. The annotators are completely unaware of the automated labels. A third doctoral student specializing in cybersecurity reviews only the comments on which the first two annotators disagree and the disagreement is resolved by majority voting.}

We create a detailed annotation guideline specifically for this task, and all annotators strictly follow these guidelines throughout the process. For sentiment annotation, we follow the sentiment annotation guidelines of previous research~\cite{van2021validity, dai2025guideline, mohammad2016practical} where comments are labeled according to their overall tone, which is determined by the presence of approval, frustration, or neutrality in the content. However, to better suit the specific needs of our task, we refine these existing guidelines to ensure the sentiment labels are well aligned with the nuances of cybersecurity-related discussions.

For emotion annotation, we follow the emotion annotation guidelines of previous
studies~\cite{canales2019emolabel, islam2022comprehensive} and these guidelines are refined to better capture the emotional tone of cybersecurity discussions because users may express unique emotional responses to cyber threats, security breaches, and digital privacy concerns. The annotation guidelines are given below.
\subsubsection{Positive} If comments express approval, confidence, reassurance, or enthusiasm regarding a cybersecurity-related issue, then the comment can be classified as positive. The positive comments can also contain optimistic or affirmative language.
\subsubsection{Negative} Comments are classified as negative if they convey any kind of frustration, anger, concern, dissatisfaction, desperation, harm, or any form of displeasure or criticism related to cybersecurity matters.
\subsubsection{Neutral} Comments are labeled as neutral if they are mostly factual or informational without expressing strong opinions. These types of comments are typically objective or neutral in tone and provide informational content without showing personal sentiment.
\subsubsection{Joy} Comments are labeled as joy when they convey positive emotions such as happiness, satisfaction, or a sense of calmness.
\subsubsection{Anger} Comments are labeled as anger when they express negative emotions such as frustration, irritation, or displeasure. These comments often include strong negative reactions to cybersecurity events like data breaches, hacking attempts, malfunctioning security systems, or ineffective security solutions.
\subsubsection{Sadness} Comments are labeled as sadness when they express disappointment, discouragement, or regret, typically in response to failed security measures, cyber incidents, or the loss of personal data. These comments often reflect a sense of helplessness or emotional distress caused by cybersecurity issues.
\subsubsection{Fear} Comments are labeled as fear when they express concern, anxiety, or apprehension about potential risks or harm related to cybersecurity. These comments often highlight future threats, emerging vulnerabilities, or increase exposure to cyberattacks, signaling users' uncertainty about online security.
\subsubsection{Surprise} Comments are labeled as surprise when they convey astonishment or unexpected reactions to cybersecurity-related events. These reactions often occur in response to newly discovered vulnerabilities, unanticipated breaches, or shocking news regarding security lapses or exploits. These comments typically reflect incredulity or unexpected astonishment.
\subsubsection{Love} Comments are labeled as love when they express affection, fondness, or appreciation towards specific cybersecurity tools, practices, or solutions. These comments often demonstrate positive attitudes towards secure systems, effective defense mechanisms, or trustworthy services, indicating users' appreciation for protective measures.

\textcolor{red}{The first two annotators followed the guidelines above to independently label 280 comments for sentiment and 280 comments for emotion. We measure the agreement between the first two annotators using Cohen’s kappa score $\kappa$. The agreement is substantial for sentiment ($\kappa = 0.87$) and moderate emotion classification ($\kappa = 0.79$).} In cases of disagreement between the first two annotators, a third annotator is engaged, and majority voting is used to determine the final label for the disputed comments.

\section{Experimental Results Analysis}
\label{results}
\subsection{Dominant Topics in Cybersecurity Discussions (RQ1)}
To answer RQ1, we utilize BERTopic to identify the discussion topics in cybersecurity-related Reddit users' discussions. Our analysis reveals 41 distinct topics that users are most engaged with in the field of cybersecurity. Among these topics, one topic is identified as an outlier (General Discussion) that does not belong to any of the topic clusters. In this paper, we exclude the general discussion topic and present most frequent 20 topics in Table~\ref{Tab: Topic Modeling results} and Table~\ref{Tab: Topic Modeling results cont} based on the number of representative comments.

\begin{sidewaystable*}
\centering
\caption{20 Most Frequently Discussed Topics, their Prevalence, Associated Keywords, and Example Comments}
\label{Tab: Topic Modeling results}
\small
\begin{tabular*}{\textheight}{@{\extracolsep{\fill}}p{0.4cm}p{2cm}p{1.4cm}p{3.1cm}p{10cm}@{}}
\toprule
\textbf{ID} & \textbf{Topic} & \textbf{Count} & \textbf{Keywords} & \textbf{Representative Comment} \\
\midrule
0 & Password \& \newline Authentication Security & 24,137 \newline (13.04\%) & password, mfa, account, access, phone & If an attacker gains access to an account with a static password, how did that happen? The likely causes are a weak password, malware, or some other lapse in operational security. Therefore, NIST has recommended focusing on the bigger picture encouraging users to use stronger passwords, utilize a password manager, enable two-factor authentication. \\
\midrule
1 & Fraud \& \newline Financial \newline Scams & 13,290 (7.18\%) & fraud, bank, credit, card, money, account, scam, number, report, identity & Lol, no, this is exactly what was told to me. I didn't want to cancel the card. Someone called in, claiming my credit card was a fraudulent account, and told the credit card company to close my card. \\
\midrule
2 & Security \newline Operations \& Compliance & 11,490 (6.20\%) & soc, security, team, compliance, job, work, pentesting & If you have a Security Operations Center (SOC) team, please reach out to them for assistance. \\
\midrule
3 & Phishing \& Email \newline Security & 7,543 (4.07\%) & phishing, email, users, link, click, people & I work in security, and while I understand the need for sending fake phishing emails to test your security, sending an email about a holiday bonus from your business to employees is still a really bad idea. \\
\midrule
4 & Malware \& \newline Reverse \newline Engineering & 4,253 (2.29\%) & malware, windows, linux, reverse engineering & Most malware reverse engineering courses should cover these topics. A good free course is followed by more advanced ones. \\
\midrule
5 & Encryption \& Quantum \newline Security & 4,028 (2.17\%) & encryption, key, quantum, drive, data, bitlocker, cryptography, disk & Perhaps this is being pedantic, but I doubt they use varying levels of encryption. Encryption methods are generally standardized. You probably just meant `security'. \\
\midrule
6 & Firewall \& \newline Network \newline Security & 3,819 (2.06\%) & firewall, ip, dns, vlan, network, traffic, server, dhcp, port & I would check the firewall logs to see if there is any unexplained external traffic to the computer. \\
\midrule
7 & Ransomware \newline Attack & 3,683 (1.99\%) & ransomware, company, insurance, attack, data, ransom & Could adding televised beatings as a punishment for ransomware criminals be an effective deterrent? \\
\midrule
8 & Vulnerability \& Patch \newline Management & 2,495 (1.34\%) & vulnerability, exploit, patch, management & I came here to comment that you should not admit to dumping the database. Once the vulnerability is confirmed, the next step should be responsible disclosure. \\
\midrule
9 & GDPR \& \newline Data Privacy & 2,455 (1.32\%) & gdpr, eu, data, privacy, european, laws, personal & Yes, our updated data protection laws were modeled after the GDPR when we left the EU. \\
\botrule
\end{tabular*}
\end{sidewaystable*}

\begin{sidewaystable*}
\centering
\caption{20 Most Frequently Discussed Topics, their Prevalence, Associated Keywords, and Example Comments (continued)}
\label{Tab: Topic Modeling results cont}
\small
\begin{tabular*}{\textheight}{@{\extracolsep{\fill}}p{0.4cm}p{2cm}p{1.4cm}p{3.1cm}p{10cm}@{}}
\toprule
\textbf{ID} & \textbf{Topic} & \textbf{Count} & \textbf{Keywords} & \textbf{Representative Comment} \\
\midrule
10 & Privacy Right \& Data \newline Protection & 2,381 (1.28\%) & privacy, people, right, care, data, government & The more you manage your privacy, the more privacy you have. \\
\midrule
11 & CVE \& RCE \newline Vulnerabilities & 2,209 (1.19\%) & cve, rce, patch, exploit, version, vulnerabilities & Serious question, not trolling: Why is the CVE system considered problematic? I'm eager to learn and appreciate all opinions. Thanks! \\
\midrule
12 & Apple \& \newline Android \newline Privacy Issues & 2,121 (1.14\%) & apple, privacy, android, google, phone, apps, spyware & It's ironic that Apple, a company so focused on privacy and security, still has these issues. \\
\midrule
13 & SIEM \& Log \newline Management & 1,865 (1.00\%) & siem, logs, alerts, splunk, log, data, alert, soc & What siem are you using? \\
\midrule
14 & AI \& Data \newline Privacy & 1,851 (1.00\%) & chatgpt, llms, security, privacy, models, ai, data & AI security is emerging not mature today only a few large orgs and research groups hire specifically for adversarial ml. \\
\midrule
15 & Surveillance \& Govt. \newline Privacy & 1,829 (0.98\%) & surveillance, camera, public, privacy, people, government & Surely not doing anything but surveillance for theft prevention i am positive. \\
\midrule
16 & Subreddit Rules \& New Posts & 1,599 (0.86\%) & sub rules, new posts, read sub, check, privacy & Hello, BigBrother! Please make sure you read the sub rules if you haven't already. \\
\midrule
17 & DDoS Attacks \& Protection & 1,449 (0.78\%) & ddos, cloudflare, isp, attack, traffic, attacks, protection, ip & Suspect considering their ddos was supposed to be the best of the bests. \\
\midrule
18 & Zero Trust \& \newline Network \newline Security & 1,281 (0.69\%) & architecture, zero trust, vpn, network, access, identity & Zero trust is when I don't trust the vendor with my data right. \\
\midrule
19 & Deepfake \& \newline Pornography & 1,281 (0.69\%) & deepfake, porn, video, ai, deepfake porn, deepfakes, people & I wonder if a rise of all this deepfake stuff is specifically because they banned porn. \\
\botrule
\end{tabular*}
\end{sidewaystable*}

Password \& Authentication is the most discussed topic with the highest number of comments (24,137) and focuses on issues such as weak passwords, multi-factor authentication (MFA), and account protection. It discusses the most common causes of breaches, such as weak passwords and malware, which allow attackers to access accounts. It also emphasizes the use of strong passwords, password managers, and two-factor authentication (2FA) to improve account security. Fraud \& Financial Scams (13,290 comments) is the second most discussed topic, focusing on financial fraud, credit card scams, and identity theft. This discusses the frustration experienced by users due to financial scams, with many stories about scammers using security to trick victims through fake phone calls and phishing scams. It emphasizes the importance of preventing financial scams and protecting personal financial data. 

Security Operations \& Compliance, with 11,490 comments, discusses Security Operations Centers and the importance of compliance in maintaining strong security. It discusses the role of SOC teams in helping to mitigate security issues. It emphasizes the importance of SOC teams in maintaining strong security in an organization. Phishing \& Email Security, with 7,543 comments, discusses phishing scams and the tricks that attackers use to obtain user information. The representative comment indicates the ongoing debate about the effectiveness and ethical implications of using phishing simulations to test security. This indicates the need to raise awareness and train users to recognize and avoid phishing attempts, which continue to be a significant threat in cybersecurity. 

Malware \& Reverse Engineering (4,253 comments), on the other hand, focuses on the study of malware for the purpose of defense against cyber threats. This explains the growing interest in malware analysis and reverse engineering as a significant defense measure. It also explains the need for education and the acquisition of knowledge as a defense against malware. Encryption \& Quantum Security (4,028 comments), as the name suggests, deals with the security of data using encryption and the implications and opportunities presented by quantum computing. The topic explains the standardization of encryption techniques and the implications for the future with the arrival of quantum computing, which might require a different approach to ensure data encryption. 

Firewall \& Network Security (3,819 comments) emphasizes the proactive steps needed to secure networks, such as checking firewall logs for unexplained external traffic, which is essential in detecting and mitigating unauthorized access. This is important in monitoring and controlling unauthorized access and ensuring the security of the network. The Ransomware Attack (3,683 comments) is another important topic, with many people suggesting extreme ways of dealing with ransomware criminals. The GDPR \& Data Privacy (2,455 comments) and the Privacy Rights \& Data Protection (2,381 comments) topics are closely related. There is much talk about data protection regulations and privacy laws. These topics show how people are worried about protecting personal data and privacy, especially with the introduction of global data protection regulations. 

In addition to the detailed analysis of the most discussed topics, several other discussion topics have also emerged within cybersecurity-related discussions on Reddit. These include DDoS Attacks \& Protection, Zero Trust \& Network Security, and Deepfake \& Pornography. While these topics are less frequently discussed compared to the top 10, they still highlight significant concerns and areas of interest within the cybersecurity landscape. For instance, DDoS Attacks \& Protection focuses on defending against distributed denial-of-service attacks, while Zero Trust \& Network Security emphasizes the growing popularity of zero-trust security models in securing network access. Deepfake \& Pornography discussions reflect ongoing concerns around the malicious use of AI and the implications of deepfake technology in the context of privacy and cybersecurity.

Based on the above discussion, we now answer the first research question (RQ1) as follows:
\begin{tcolorbox}[
colback=blue!5!white,
colframe=blue!75!black,
width=\textwidth,
boxrule=0.3pt,
arc=1mm,
boxsep=-2pt, left=5pt, right=5pt
]
\textbf{Answer to RQ1:} The main themes in cybersecurity-related discussions on Reddit between 2020 and 2025 revolve around key security issues, like protecting accounts and preventing fraud. Many discussions focus on ongoing threats, such as phishing and ransomware, while others look at the challenges posed by new technologies. There’s also a strong focus on privacy, data protection, and the importance of following security rules. As cybersecurity practices evolve, people are talking more about things like zero-trust security and the risks that come with emerging technologies, like artificial intelligence.
\end{tcolorbox}

\subsection{Overall Sentiment in Cybersecurity Discussions (RQ2)}
To address RQ2, we apply VADER to categorize discussions into positive, neutral, and negative sentiment. Table~\ref{tab:sentiment_overall} presents the overall sentiment distribution in \textit{Reddit} cybersecurity discussions, along with representative comments for each sentiment category.

\begin{table*}[htbp]
\centering
\caption{Distribution of Postitive, Neutral, and Negative  Sentiments with Representative Comments in Cybersecurity Related Online Discussions on Reddit }
\label{tab:sentiment_overall}
\renewcommand{\arraystretch}{1.25}
\begin{tabular}{@{}llrp{8cm}@{}}
\toprule
\multirow{2}{*}{\textbf{Sentiment}} & \multicolumn{3}{c@{}}{\textbf{Comments}} \\
\cmidrule(l){2-4}
 & \textbf{Count} & \textbf{\%} & \textbf{Representative Comment} \\
\midrule
Positive & 104,277 & 56.35 & I feel more confident after learning security basics and reading advice from this community. \\
Neutral & 17,268 & 9.33 & Can someone explain how this vulnerability works and whether it affects my system? \\
Negative & 63,504 & 34.31 & I lost money to a phishing scam and it feels impossible to recover once your data is stolen. \\
\botrule
\end{tabular}
\end{table*}

We see that almost 90.0\% of the discussions are either positive or negative, indicating that the vast majority of comments in cybersecurity-related discussions revolve around concerns, frustrations, or positivity related to cybersecurity. This also indicates that while neutral sentiment exists, it is less prevalent in cybersecurity-related discussions. For instance, positive sentiment comprises 56.35\% of the comments, which is more than half of all comments and making it the most frequent sentiment category. The representative positive comment illustrates how expressions of confidence or reassurance after learning about cybersecurity practices are captured by the classifier as positive sentiment.

On the other hand, neutral sentiment accounts for only 9.33\% of the comments, making it the least significant sentiment category in cybersecurity-related discussions. The neutral comments represent discussions where users are asking technical questions or seeking clarification about vulnerabilities, without expressing a clearly positive or negative tone. This indicates that discussions where users often seek technical clarification or ask questions without expressing a definitive emotional stance. However, negative sentiment represents more than one-third of the comments, which is 34.31\%. The representative comment presents the personal experiences of users related to phishing scams.

\subsubsection{\textbf{Sentiment Polarity Distribution}}

\begin{figure}[htbp]
    \centering
    \includegraphics[scale=0.38]{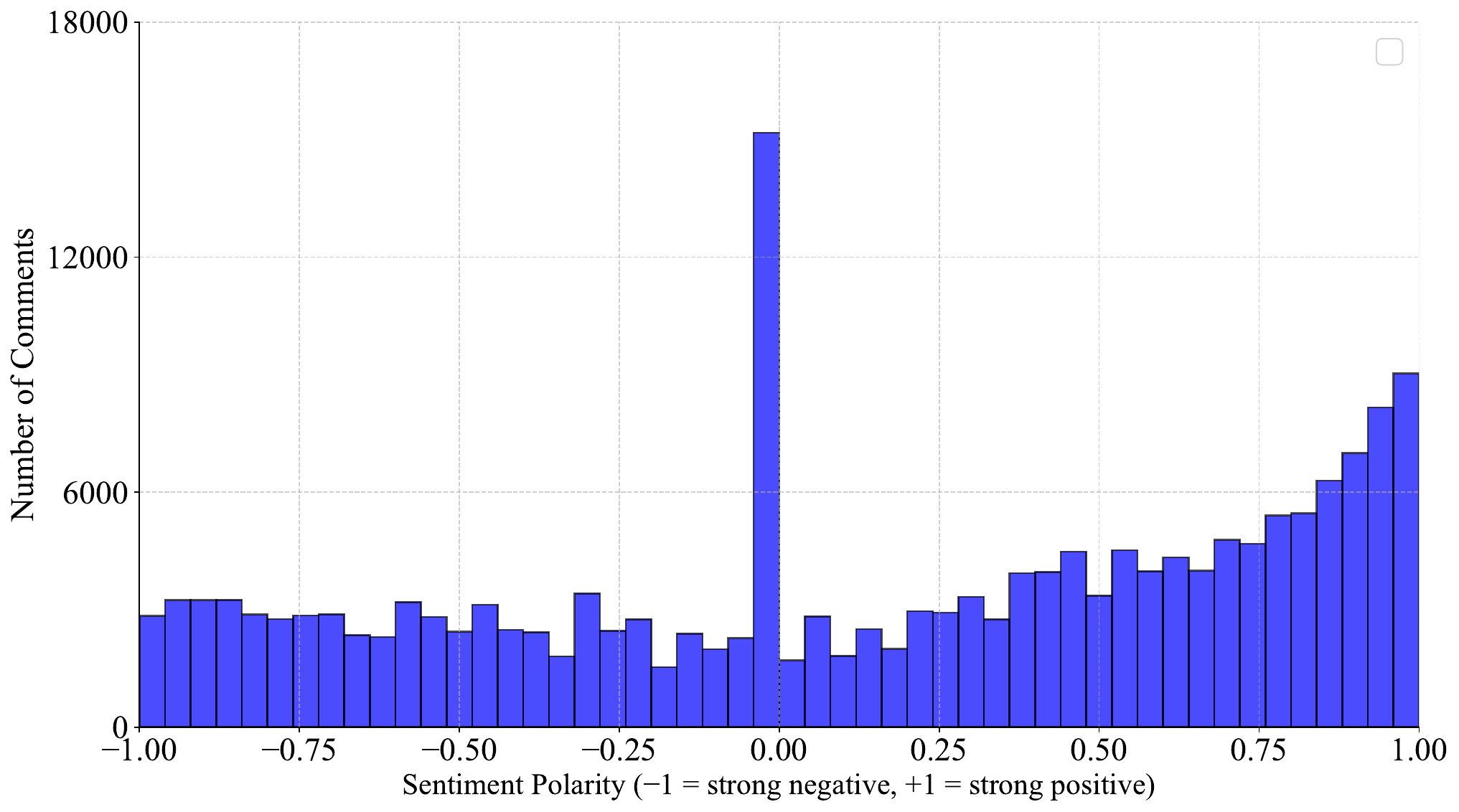}
    \vspace{0.1cm}
    \caption{Distribution of Sentiment Polarity Across Cybersecurity Related Comments}
    \label{fig:sentiment_polarity}
    \vspace{-0.2cm}
\end{figure}

Figure~\ref{fig:sentiment_polarity} shows the distribution of sentiment polarity across all cybersecurity-related comments. While categorical analysis shows how many comments are positive, neutral, or negative, polarity analysis shows how strongly those sentiments are expressed. Sentiment polarity scores are obtained from the VADER sentiment analysis tool, which assigns a polarity score reflecting the strength of positive or negative sentiment for each comment. The X-axis represents the sentiment polarity, while the Y-axis shows the number of comments corresponding to each sentiment polarity, ranging from -1.0 to +1.0.

\textcolor{red}{The tallest bar in Figure~\ref{fig:sentiment_polarity} corresponds to a narrow interval of compound scores near zero. As shown in Table~\ref{tab:sentiment_overall}, 17,268 comments (9.33\%) have scores strictly between \(-0.05\) and \(+0.05\) and are classified as neutral. Positive comments span several score intervals and account for the largest share overall (56.35\%). On the positive side, the number of comments per interval generally increases toward \(+1.0\). Negative scores are more evenly spread across intervals, with fewer comments near \(-1.0\) than near \(+1.0\). This indicates that strong negative feelings are less common than strong positive ones.}

\subsubsection{\textbf{Topic-Wise Distribution of Sentiments}}

\begin{figure}[htbp]
    \centering
    \includegraphics[scale=0.45]{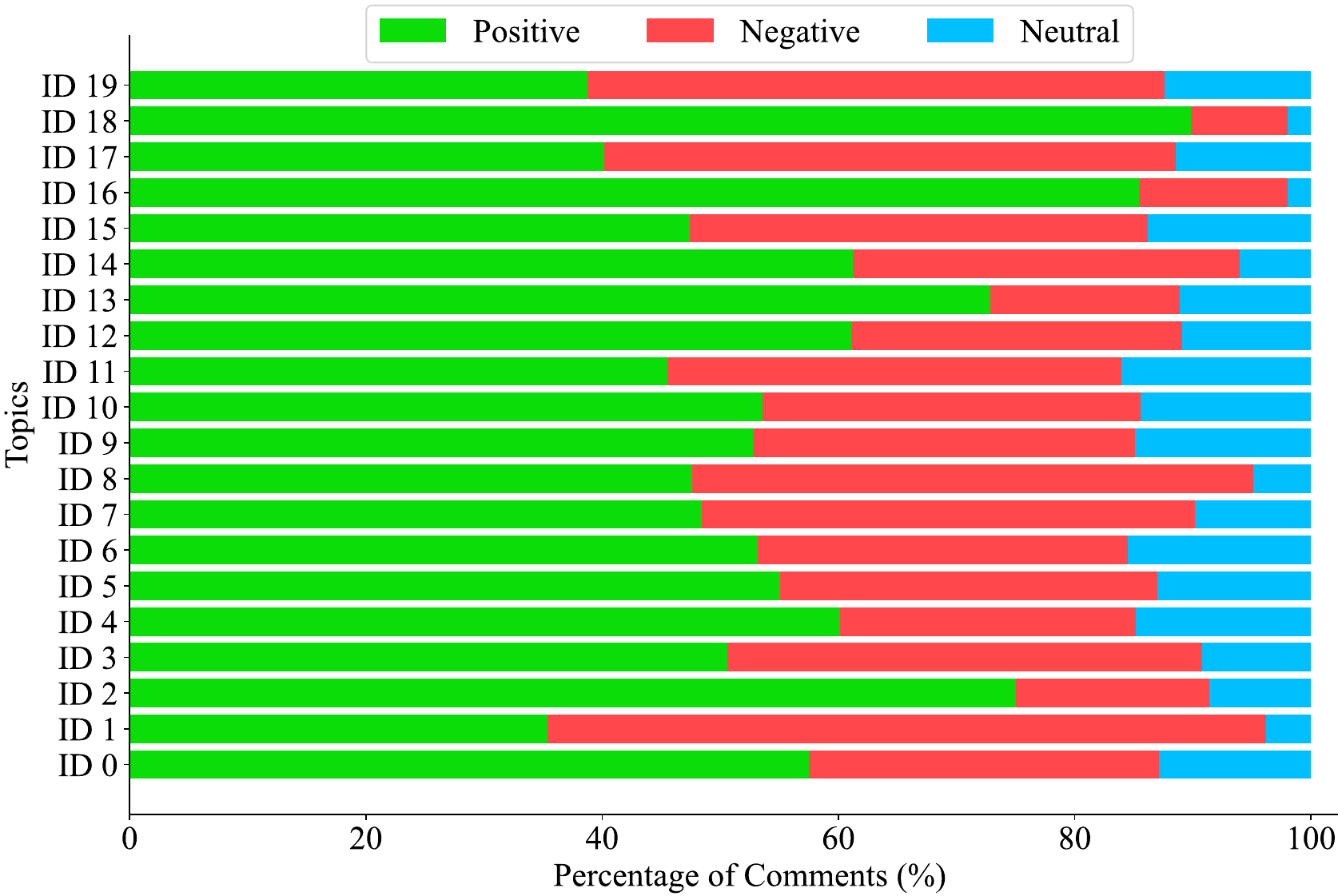}
    \vspace{0.2cm}
    \caption{Topic-wise  Distribution of Sentiments in Cybersecurity Discussions on Reddit}
    \label{fig:placeholder1000}
\end{figure}

Figure~\ref{fig:placeholder1000} shows how the sentiments (positive, negative, and neutral) are distributed across different cybersecurity topics. From the stacked bar chart, we can see that ID 2 (Security Operations \& Compliance), ID 13 (SIEM \& Log Management), ID 16 (SUbreddit Rules \& New Posts), and ID 18 (Zero Trust \& Network Security) stand out with nearly 75\% of the comments in the positive (green) zone. This shows that these topics have received an overwhelmingly positive response, with most of the comments reflecting approval or satisfaction.

To better understand the nature of this positive sentiment, we present several representative comments. For ID 2, one user stated: “Compliance is great if you can stay organized.” For ID 13, a user commented: “Well said. Plan your deployment so you’re positioned to make the next change with less effort. I would start by decoupling data ingestion and retention from the SIEM. These are huge reasons why it’s hard to move to a new SIEM.” For ID 16, “Hello u/happyimpact! Please make sure you read the subreddit rules if you haven’t already. This is an automatic reminder left on all new posts. Check out the r/privacy FAQ if you have any questions or concerns.” Finally, ID 18, “You can rest assured that your Zero Trust implementation is complete once you sign the bottom line.”

On the other hand, ID 1 \textcolor{red}{(Fraud \& Financial Scams)}, ID 3 (Phishing \& Email Security), ID 11 (CVE \& RCE Vulnerabilities), ID 17 (DDoS Attacks \& Protection), and ID 19 (Deepfake \& Pornography) have the highest percentage of negative comments (red) compared to others, with the red bars taking up most of the space in these topics. This indicates strong dissatisfaction or frustration from the users, and it’s clear that these topics have sparked significant negative reactions. However, the number of neutral comments (those that are neither positive nor negative) is very low in almost all topics. In fact, neutral comments make up less than 20\% in each topic. This shows that most of the discussions are either very positive or very negative, only a small portion share the neutral discussions.

We present below examples of negative comments from the topics with the highest number of negative responses. For ID 1: “So you weren’t scammed, you were robbed. It’s not fraud, it’s a robbery. Did you call the police?” For ID 3: “Every place I’ve worked has never done a phishing test regarding bonuses.” For ID 11: “The CVE system yet again proves how garbage it is.” For ID 17: “DDoS is multiple attackers and one target. This is a strange assignment outside of a lab environment.” For ID 19: “Deepfake? I want the original every time.”


\textcolor{red}{Moreover, we perform a Pearson's Chi-square~\cite{mchugh2013chi} test of independence to determine whether the sentiment distribution differs across the topics. Specifically, we use a contingency table with one row per topic and one column for each sentiment label (positive, negative, and neutral). Each cell contains the number of comments with the corresponding topic and sentiment label. The test yields \(\chi^2 = 11{,}083.74\), \(p < 0.001\), with Cramér’s \(V = 0.223\). The \(p\)-value indicates a statistically significant association between topic and predicted sentiment. In other words, the shares of comments that are labeled as positive, negative, or neutral vary across the topics.}

\subsubsection{\textbf{Comparison Between Manual and Automated Classification of Comments into Sentiment Categories}} 
\begin{figure}[htbp]
    \centering
    \includegraphics[scale=0.5]{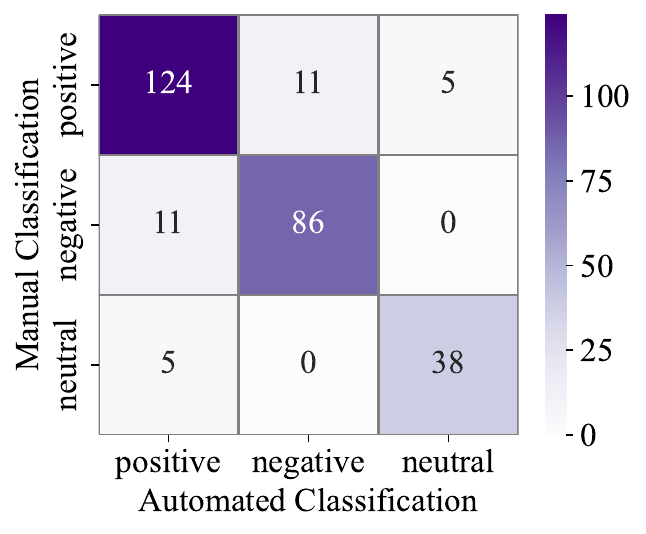}
    \caption{\textcolor{red}{Confusion Matrix for Comparing Automated and Manual Classification of Sentiments Detected in Cybersecurity Related Online Discussions on Reddit}}
    \label{fig:placeholder1}
\end{figure}

\textcolor{red}{Figure~\ref{fig:placeholder1} compares the manual and VADER's automated classification of sentiments. The rows represent the manual
classifications, and the columns represent the automated classifications.}

\textcolor{red}{124 of the 140 comments manually characterized as positive 
match with the automated classification, 11 are identified negative, and five are identified neutral in
the automated classification. Of the 97 comments manually classified as negative,
86 match with the automated classification while 11 are identified positive. 38 of the 43 comments
manually classified as neutral agree with the automated classification while five are identified
positive. The most frequent disagreement is between positive and negative
sentiments, with 11 comments in each direction.}

\textcolor{red}{Table~\ref{tab:classification_report}
presents the precision, recall, and F1-score of automated
sentiment detection (with respect to manual labeling)
across the three sentiment categories. The automated
classification agrees with the manual classification
on 248 of the 280 comments. VADER achieves an F1-score
of 0.89 for both positive and negative sentiments
and 0.88 for neutral sentiment.}

\begin{table}[htbp]
    \centering
    \color{red}
    \captionsetup{width=\linewidth}
    \caption{VADER's Sentiment Detection Performance}
    \label{tab:classification_report}
    \begin{tabular}{lrrr}
        \hline
        \textbf{Sentiment Label} & \textbf{Precision}
        & \textbf{Recall} & \textbf{F1-Score} \\
        \hline
        \textbf{Positive} & 0.89 & 0.89 & 0.89 \\
        \textbf{Negative} & 0.89 & 0.89 & 0.89 \\
        \textbf{Neutral}  & 0.88 & 0.88 & 0.88 \\
        \hline
    \end{tabular}
\end{table}

Based on the above discussions, we now answer the second research question (RQ2) as follows:

\begin{tcolorbox}[
colback=blue!5!white,
colframe=blue!75!black,
width=\textwidth,
boxrule=0.3pt,
arc=1mm,
boxsep=-2pt, left=5pt, right=5pt
]
\textbf{Answer to RQ2:} Cybersecurity-related discussions on Reddit are largely polarized, as most comments are expressed with either positive or negative sentiment. Moroever, topics related to security practices and advanced technologies tend to receive the highest number of positive comments. On the other hand, topics related to security vulnerabilities, breaches, and emerging threats have a higher number of negative comments. However, majority of discussions carry weak to moderate sentiment strength.
\end{tcolorbox}

\subsection{Overall Emotion in Cybersecurity Discussions (RQ3)}

To answer RQ3, we apply a DistilBert-based-uncased emotion model to identify the emotions expressed in Reddit cybersecurity discussions. However, we exclude neutral comments from the emotion analysis because they generally do not carry any distinct emotions, and therefore, do not contribute to understanding the emotional engagement in the discussions. 

\begin{sidewaystable*}[htbp]
\centering
\caption{Overall Distribution of Emotions in Cybersecurity Discussions on Reddit}
\label{tab:emotion_overall}
\small
\begin{tabular*}{\textheight}{@{\extracolsep{\fill}}lrp{15cm}@{}}
\toprule
\textbf{Emotion} & \textbf{Count (\%)} & \textbf{Representative Comment} \\
\midrule
\textcolor{red}{Joy} & \textcolor{red}{78,619 (46.86\%)} & And thanks to Microsoft's engineering in this case my only solution seems to be to whitelist the entire domain by fooling MS into thinking our customer is a phishing training provider, which will bypass ALL filtering for ALL their emails --- not just these purchase notifications. \\
\midrule
\textcolor{red}{Anger} & \textcolor{red}{47,646 (28.40\%)} & Oh please use your brain. It is far more likely that all websites except known used sites are being blocked, then sites are being unblocked as required. Be part of the solution, not part of the problem. I've worked with admins that hide behind the excuse ``it's for security'' with no other points. Trust me, you don't want to be that guy --- the one that ends up getting yelled at for blocking processes, then comes back here to rant. Make decisions that benefit everyone, not satisfy your ego. If it's for security, show me the proof, show me the event logs, show me the CVE report. \\
\midrule
\textcolor{red}{Fear} & \textcolor{red}{19,626 (11.69\%)} & The big scare is malware spreading from an infected personal device onto our network resources (SharePoint, users' OneDrive, etc.). We have a bunch of controls in place including Purview and conditional access policies effectively blocking users from downloading documents to a personal device. Once we have VDI, we would lock down access from personal devices to only Intune-compliant devices. \\
\midrule
\textcolor{red}{Sadness} & \textcolor{red}{18,592 (11.08\%)} & I am having trouble understanding what each of these commands do. I want to see exactly what they do at the packet level, so I am analyzing and documenting every packet sent and received when I run each individual command with Wireshark. But each command sends and receives exactly the same thing. I may be doing something wrong with Wireshark. I'm just wondering what I am missing. \\
\midrule
\textcolor{red}{Surprise} & \textcolor{red}{2,549 (1.52\%)} & That is true, but when they start encrypting your data, at that point it's a bit obvious you have been infiltrated. Some ransomware attacks have had the attackers in people's systems for months. Then you get the reputational damage of basically not knowing what was stolen, and finally they report you to the authorities if you don't publicly own up to it. I was surprised to hear recently that insurance companies insuring against ransomware attacks normally negotiate with the criminals and pay the ransom. \\
\midrule
\textcolor{red}{Love} & \textcolor{red}{749 (0.45\%)} & Great thought! Maybe they might not have a number-matching technique, but for now it is the safest. So having it first is a real check; if it's not available, then bringing up this one is vital for an enterprise. Coming to the Yubikey, I think this is a really good source to use. Really loving this modern technology --- this might be the future for MFA security. \\
\botrule
\end{tabular*}
\end{sidewaystable*}

\textcolor{red}{Table~\ref{tab:emotion_overall} shows that discussions are dominated by joy and anger, with joy being the most common emotion, making up 46.86\% of the comments.} This indicates that many users express positive feelings, likely related to solving problems or gaining knowledge within the community. The representative comment for joy highlights a sense of accomplishment, especially when users solve issues or bypass security filters. However, similar to joy, anger-related emotions are also common, indicating that frustrations and concerns about security issues are nearly as frequent. The representative comment for anger reflected users' dissatisfaction with strict security measures and inefficiencies in administrative policies, showing the challenges and frustrations that users often face in cybersecurity.

\textcolor{red}{Moreover, both sadness- and fear-related discussions are almost the same. Sadness appears in 11.08\% of the comments, and the example comments indicates that users sometimes struggles in learning or understanding cybersecuirty tools or tasks. Fear, which accounts for 11.69\%, with many users expressing concern about the risks of security vulnerabilities and cyber threats.} The representative comment for fear highlights anxiety about malware spreading from personal devices to organizational networks. Interestingly, both surprise and love are the least common emotions in cybersecurity discussions. Users express surprise over unexpected developments like ransomware attacks and reactions from insurance companies, while expressions of love are even rarer, reflecting occasional appreciation for cybersecurity tools or solutions.

\subsubsection{\textbf{Emotion Intensity Distribution}}
\begin{figure}[htbp]
    \centering
    \includegraphics[scale=0.35]{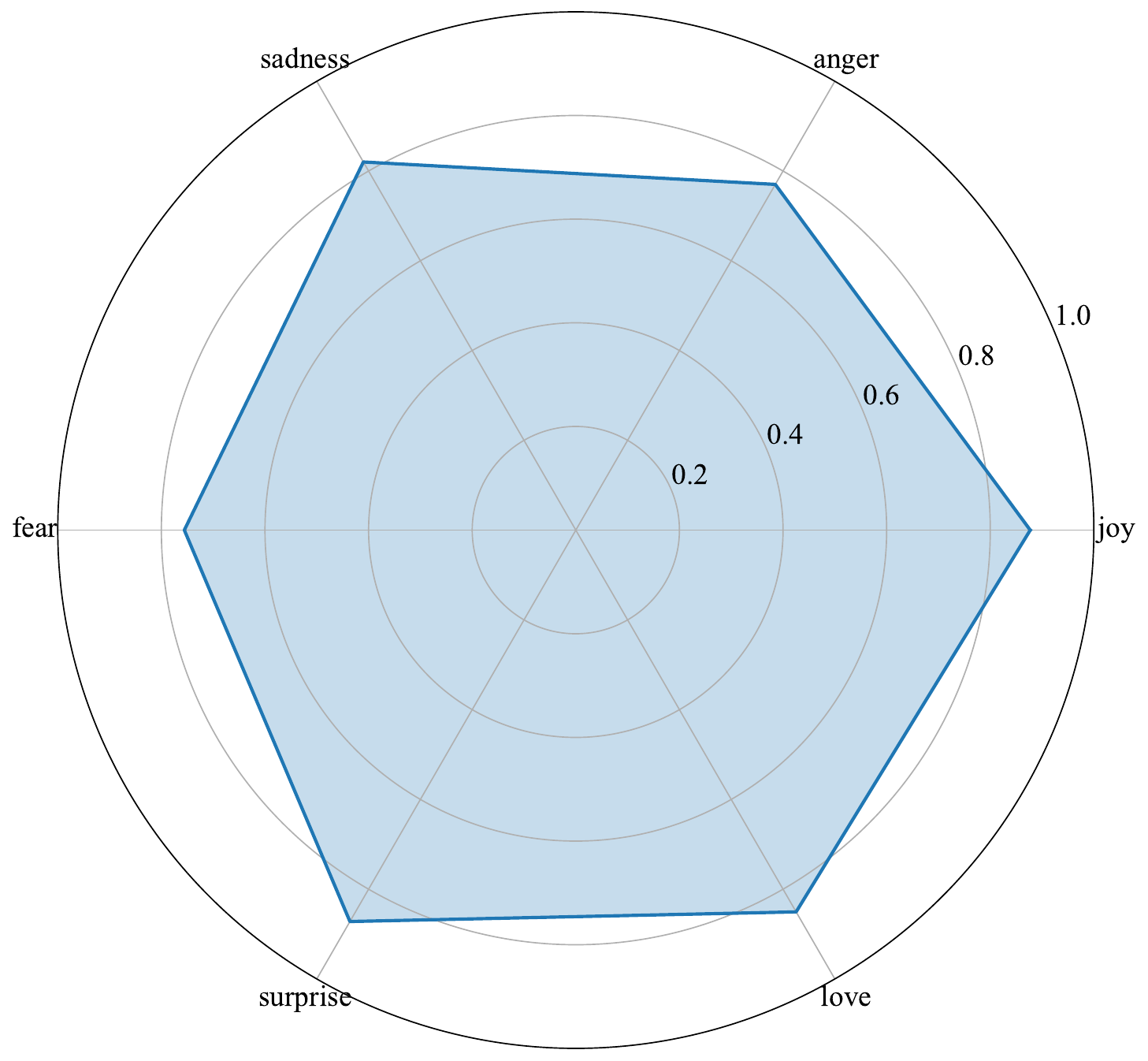}
    \vspace{0.2cm}
    \caption{Radar Plot of  Emotions' Intensity in Cybersecurity Discussions on Reddit}
    \label{fig:placeholder5555}
\end{figure}

Figure~\ref{fig:placeholder5555} presents a radar plot showing the average intensity of different emotions expressed in cybersecurity-related discussions. Unlike the overall emotion distribution, which reflects how often each emotion appears, this radar plot highlights how strongly each emotion is expressed when it occurs. 

As shown in the Figure~\ref{fig:placeholder5555}, except fear and anger, all other emotions exhibit the highest intensity levels and this indicates that when comments are classified under these emotions, they tend to be expressed with comparatively stronger emotional signals. In contrast, emotions such as fear and anger show moderate intensity, suggesting that these emotions are present but are generally conveyed in a less forceful manner.

\subsubsection{\textbf{Topic-Wise Distribution of Emotions}}\label{sec:topicwise-emotion}
\begin{figure}[htbp]
    \centering
    \includegraphics[scale=0.44]{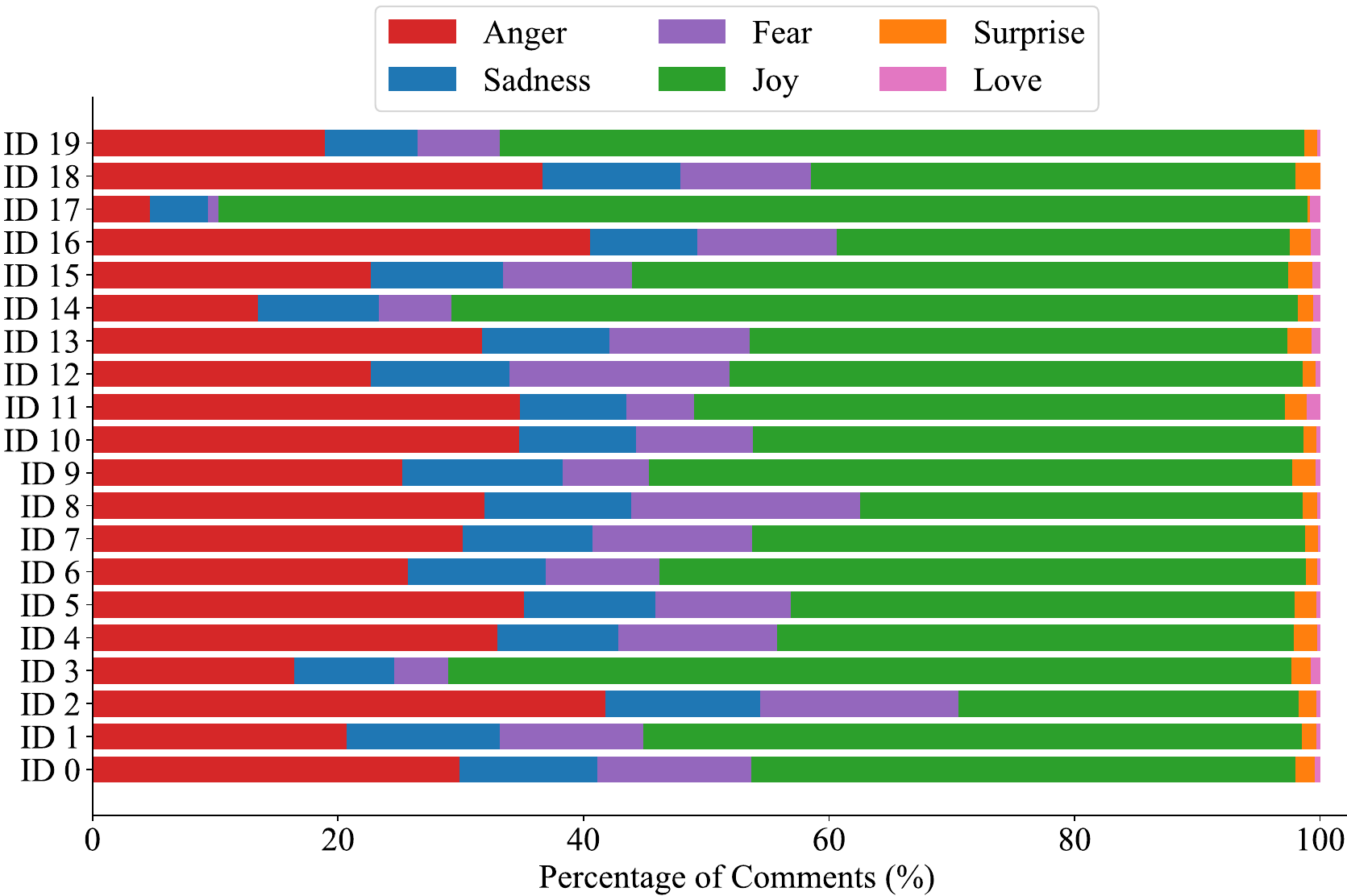}
    \vspace{0.2cm}
    \caption{Topic-wise Distribution of Emotions in Cybersecurity Discussions on Reddit}
    \label{fig:placeholder101}
\end{figure}

For the emotion distribution across topics, Figure~\ref{fig:placeholder101} illustrates how various emotions, including anger, sadness, fear, joy, surprise, and love, are distributed among different cybersecurity topics. Upon examining the stacked bar chart, it's clear that joy (represented in green) dominates the majority of the topics. Notably, topics such as ID 1 \textcolor{red}{(Fraud \& Financial Scams)}, ID 3 (Phishing \& Email Security), ID 6 (Firewall \& Network Security), ID 9 \textcolor{red}{(GDPR \& Data Privacy)}, ID 14 (AI \& Data Privacy), ID 17 (DDoS Attacks \& Protection), all have more than 50.0\% of their comments attributed to joy, indicating that these topics evoke a positive emotional response from users. The high prevalence of joy indicates that these topics tend to generate a sense of satisfaction, approval, or optimism among the respondents.

In contrast, certain topics like ID 2 (Security Operations \& Compliance), ID 4 (Malware \& Reverse Engineering), ID 5 (Encryption \& Quantum Security), ID 8 (Vulnerability \& Patch Management), ID 10 \textcolor{red}{(Privacy Right \& Data Protection)}, ID 12 \textcolor{red}{(Apple \& Android Privacy Issues)}, ID 16 (Subreddit Rules \& New Posts), and ID 18 (Zero Trust \& Network Security) present more anger (red), fear (purple), and sadness (blue) emotions, suggesting a high level of frustration, concern, and negative sentiment surrounding these topics. These emotions point to the difficulties, concerns, and potential dissatisfaction that users feel about these specific cybersecurity issues. For example, anger is prominent in topics where users may feel that security practices are insufficient, ineffective, or too complex, while sadness and fear likely reflect concerns about data privacy, breaches, and the potential consequences of security failures.

\textcolor{red}{Surprisingly, in Topic 18 (Zero Trust \& Network Security), 89.85\% of comments are positive in Figure~\ref{fig:placeholder1000} whereas, in Figure~\ref{fig:placeholder101}, almost 60\% of the comments are classified with negative emotions anger, fear, or sadness. This seeming contradiction is due to the defferences in how the corresponding tools VADER and DistilBERT work. VADER and DistilBERT assess largely \emph{different} aspects of the same comment. VADER estimates overall sentiment polarity using a lexicon and rules while DistilBERT uses the surrounding text to predict a specific emotion.  Thus, classifications can differ when a comment contains mixed sentiment or uses sarcasm. Positive wording can contribute to a positive VADER score even when the comment conveys anger, fear, or sadness. The following examples illustrate how these classifications happen together in the same comments. VADER characterized all three comments as positive while DistilBERT assigned a different emotion to each.} 

\textcolor{red}{Consider the comment, “I've had a remote access trojan on my computer before, lead to extremely creepy circumstances. Nice to see world governments want to make this world as close to an Orwellian nightmare as possible.” 
DistilBERT correctly captures `fear' in the comment.
However, the phrase “Nice to see” reads as sarcastic in the context of the author’s alarm about surveillance, which leads VADER to capture a positive sentiment in the comment.
Consider another comment in which DistilBERT identifies `anger', “You got that wrong. We have good privacy regulations for corporations. But the government can violate them no problem. Rules are for other people, not for themselves. After all, it would be a shame, if the gov would be not allowed to have full access to their citizens devices, now, would it?” 
In this comment, the author praises the privacy regulations for corporations, which leads VADER to correctly identify positive sentiment in the comment.  
In another comment, “When I was closest it worked great directly on the server, but the tool was unavailable anywhere else,” DistilBERT rightly identifies sadness due to the commenter's expression of disappointment for unavailability of the tool. However, the commented also praises the tool’s performance, which causes VADER correctly identify positive sentiment in the comment.}

Interestingly, `surprise' and `love' (orange and pink bars respectively in Figure~\ref{fig:placeholder101}) are less represented across the topics, indicating that surprise and love are less common emotional reactions in the discussions. This suggests that most conversations are more focused on either dissatisfaction, such as anger, or satisfaction, such as joy. The presence of multiple emotions highlights the polarized nature of the discussions surrounding cybersecurity topics. While some topics generate positive emotions such as joy, others evoke more negative emotions like anger and fear, showing the varied emotional reactions from users across different areas of cybersecurity.


\textcolor{red}{We perform Pearson's Chi-square test of independence~\cite{mchugh2013chi} to determine whether the emotion distribution differs across the topics identified by BERTopic. Specifically, we use a contingency table with one row per topic and one column for each predicted emotion (anger, fear, joy, love, sadness, and surprise). Each cell contains the number of comments with the corresponding topic and emotion label. The test yields \(\chi^2 = 9{,}451.48\), \(p < 0.001\), with Cramér's \(V = 0.138\). The \(p\)-value indicates a statistically significant association between topic and predicted emotion. In other words, the shares of comments labeled as anger, fear, joy, love, sadness, or surprise vary across topics.}

\subsubsection{\textbf{Comparison Between Manual and Automated Classification of Comments into Emotion Categories}}

\begin{figure}[htbp]
    \centering
    \includegraphics[scale=0.45]{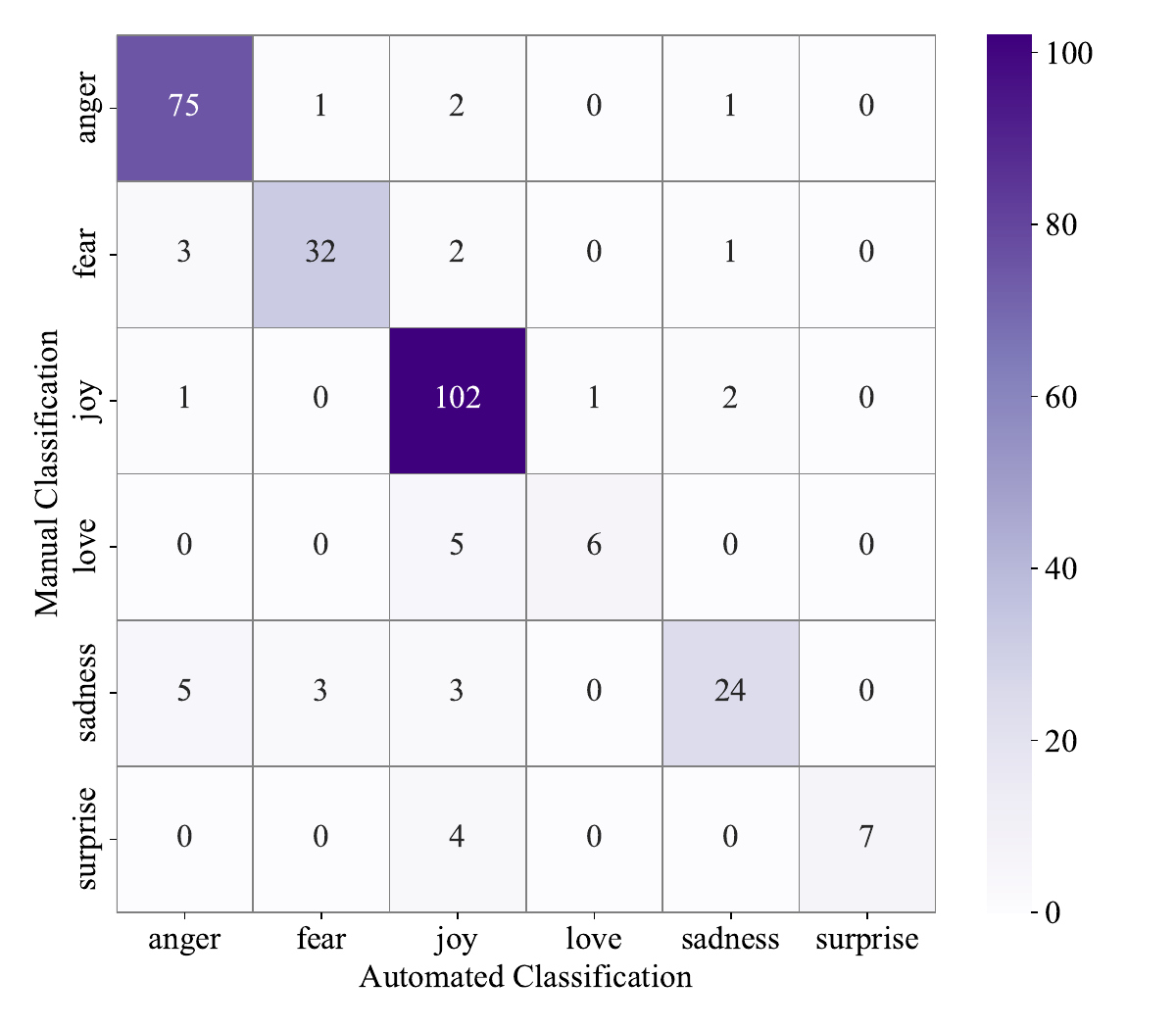}
    \caption{\textcolor{red}{Confusion Matrix for Comparing Automated and Manual Classification of Emotions Detected in Cybersecurity Related Online Discussions on Reddit}}
    \label{fig:placeholder2}
\end{figure}

\textcolor{red}{Figure~\ref{fig:placeholder2} compares DistilBERT's automated emotion
classification with the manual classification of 280 comments. The rows represent the
manual classification, which serve as the ground-truth for reference, and the columns represent
the automated classification. Automated and manual classifications agree on 246 comments
(87.9\%) and disagree on 34.}

\textcolor{red}{Of the 106 comments manually labeled with joy, 102 are also labeled the same by automated classification. The remaining four are labeled with sadness (2),
anger (1), or love (1). Of the 79 comments manually labeled with anger,
75 receive the same label from automated classification. The other four are labeled with joy
(2), fear (1), or sadness (1). Of the 38 comments manually labeled with fear,
32 receive the same label from automated classification. The remaining six are labeled with
anger (3), joy (2), or sadness (1).}

\textcolor{red}{The most disagreements occur in capturing `sadness'. Of the 35 comments
manually labeled with sadness, 24 receive the same label from automated classification.
The other 11 are labeled with anger (5), fear (3), or joy (3).
Of the 11 comments manually labeled as love, six receive the same
label from automated classification and five are labeled with joy. Of the 11 comments manually
labeled with surprise, seven are classified the same by automated classification while four are
labeled with joy.}

\textcolor{red}{Table~\ref{tab:emotion_classification_report}
presents the precision, recall, and F1-score of
DistilBERT's detection of the six categories of emotions. F1-scores are the highest in the detection of anger (0.92) and joy (0.91). Precision reaches 1.00 for `surprise', although recall remains 0.64. Every comment that DistilBERT labels as `surprise' is also manually labeled as `surprise'. However, some comments manually labeled as `surprise' receive a different emotion label from DistilBERT. The lowest recall (0.55) and F1-score (0.67) occur in the detection of `love'.}

\begin{table}[htbp]
    \centering
    \color{red}
    \captionsetup{width=\linewidth}
    \caption{DistilBERT's Emotion Classification Performance}
    \label{tab:emotion_classification_report}
    \begin{tabular}{lrrr}
        \hline
        \textbf{Emotion} & \textbf{Precision}
        & \textbf{Recall} & \textbf{F1-Score} \\
        \hline
        \textbf{Anger}    & 0.89 & 0.95 & 0.92 \\
        \textbf{Fear}     & 0.89 & 0.84 & 0.86 \\
        \textbf{Joy}      & 0.86 & 0.96 & 0.91 \\
        \textbf{Love}     & 0.86 & 0.55 & 0.67 \\
        \textbf{Sadness}  & 0.86 & 0.69 & 0.76 \\
        \textbf{Surprise} & 1.00 & 0.64 & 0.78 \\
        \hline
    \end{tabular}
\end{table}

Based on the above analysis, we now derive the answer to the third research question (RQ3) as follows:

\begin{tcolorbox}[
colback=blue!5!white,
colframe=blue!75!black,
width=\textwidth,
boxrule=0.3pt,
arc=1mm,
boxsep=-2pt, left=5pt, right=5pt
]
\textbf{Answer to RQ3:} Joy is the most frequent emotion expressed in cybersecurity-related discussions. Anger follows closely behind, with a significant portion of users expressing frustration with security measures and administrative issues. Fear and sadness also appear frequently, with users expressing concerns about vulnerabilities. \textcolor{red}{Surprisingly, topics related to fraud \& financial scams, phishing, and data privacy have a more positive emotional response.} In contrast, topics related to security operations, malware, \textcolor{red}{privacy rights, privacy issues of Apple \& Android}, and vulnerabilities generate higher levels of anger, fear, and sadness, indicating frustration and concern among users.
\end{tcolorbox}

\subsection{Temporal Evolution of Discussion Themes, Sentiment, and Emotion (RQ4)}
\subsubsection{\textbf{Evolution of Discussions Over Time}}

In 2020, cybersecurity discussions mainly focus on network security and data privacy. Topics like firewalls, VPNs, and network traffic are key, reflecting concerns about securing networks from external threats. Privacy remains a major concern, with discussions about encryption, data protection, and surveillance by tech giants like Apple and Google. Password protection, including password managers and multi-factor authentication (MFA), gains attention, along with growing concerns about phishing and social engineering.

In 2021, the focus shifts toward stronger authentication methods like MFA, Single Sign On (SSO), and Azure AD. Vulnerabilities and exploits, particularly in Microsoft Exchange, become more prominent, highlighting the need for proactive patch management. Data privacy laws, such as GDPR, emerge as key topics, along with increasing concerns about ransomware and the need for data recovery.

By 2022, ransomware becomes a major concern, with discussions on data recovery, immutable backups, and mitigation strategies. As more organizations adopt cloud technologies, cloud security gains importance, along with the need for cloud compliance. Phishing discussions expand to focus on phishing simulations and user training, while privacy discussions shift toward government surveillance and GDPR compliance.

In 2023, zero trust security becomes a central theme, focusing on identity-based security and continuous verification. Ransomware, privacy, and MFA continue to be key topics, with discussions on state surveillance and personal data privacy growing. Cloud security remains a dominant theme due to the increasing reliance on cloud infrastructures.

By 2024, zero trust evolves with more emphasis on identity and access management (IAM) and MFA for securing cloud environments. Ransomware discussions focus on immutable backups and ransomware-as-a-service. Privacy concerns grow, with increasing discussions on data rights, government surveillance, and the surveillance state. Cloud security becomes more integrated into broader cybersecurity strategies.

In 2025, zero trust remains fundamental, with a focus on advanced authentication and secure access management. Ransomware concerns shift to recovery, immutable backups, and advanced mitigation strategies. Privacy becomes a key issue, with growing discussions about government surveillance and the expectation of privacy. Finally, exploit management and vulnerability patching evolve from reactive to proactive approaches, reflecting a more comprehensive, risk-based approach to cybersecurity.

\subsubsection{\textbf{Evolution of Sentiments Over Time}}

\begin{figure}[htbp]
    \centering
    \includegraphics[scale=0.38]{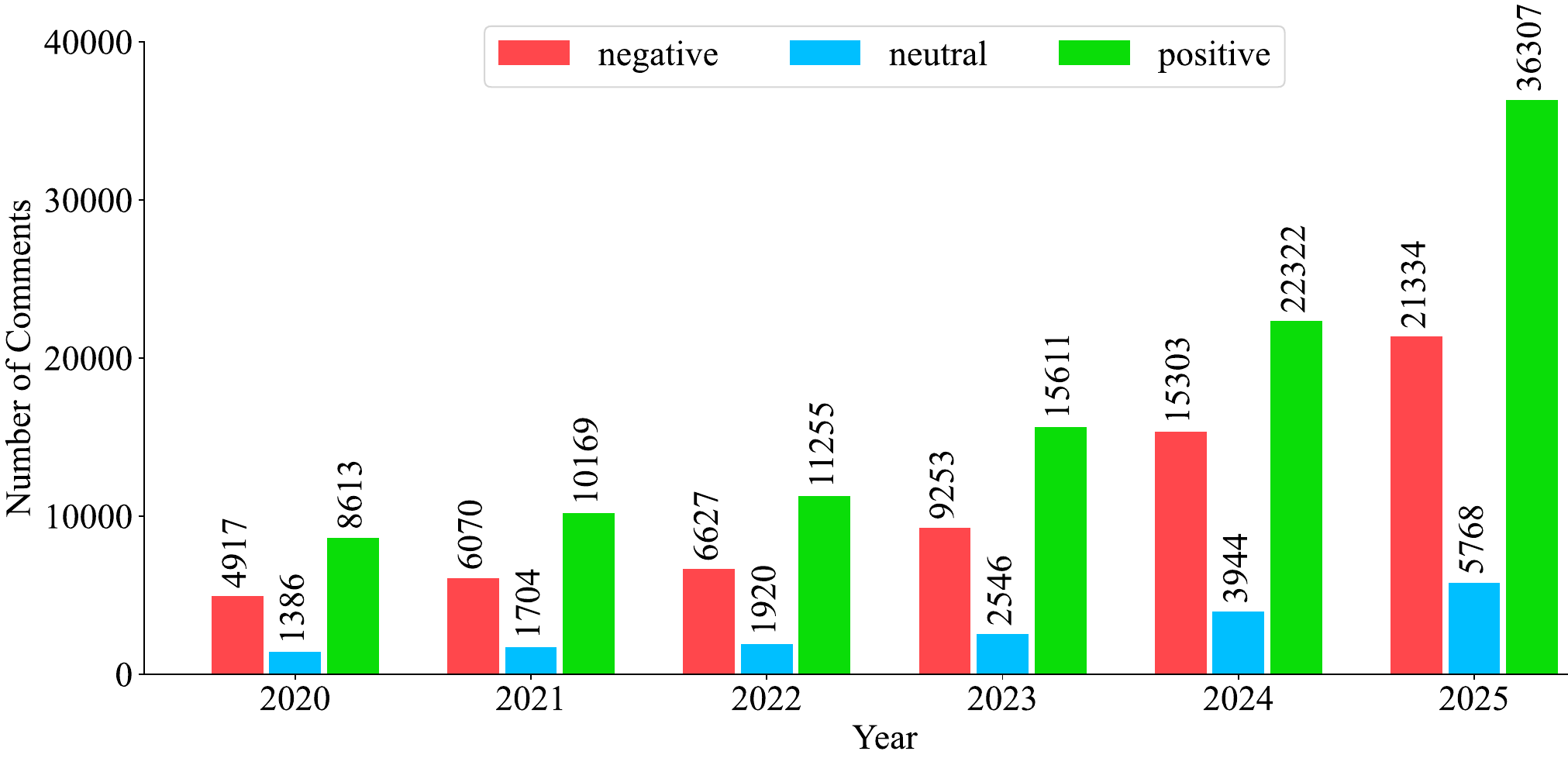}
    \caption{Evolution of Different Sentiments in Cybersecurity Discussions on Reddit}
    \label{fig:temporal sentiment}
\end{figure}

Figure~\ref{fig:temporal sentiment} illustrates the evolution of sentiment in cybersecurity related Reddit discussions from 2020 to 2025. The number of comments across all sentiment categories shows a steady increase, indicating growing engagement with cybersecurity topics. An interesting pattern emerges across all years, where positive comments consistently outnumber negative ones, and neutral comments remain the least frequent throughout the entire period. Positive comments (green bars) make up the largest portion, rising from 8,613 in 2020 to 36,307 in 2025, reflecting a generally optimistic response to cybersecurity discussions. Negative comments (red bars) also increase, from 4,917 in 2020 to 21,334 in 2025, indicates growing concerns or dissatisfaction in cybersecurity-related discussions. Here, there is an interesting pattern is that accross all years one pattern is same positive is higher then negative and neutral is the lowest.

Firstly, we perform a Chi-square test~\cite{tallarida1987chi} for the overall sentiment distribution, which looks at how the three sentiment categories (negative, neutral, and positive) are distributed together across the years. The p-value ($8.97 \times 10^{-33}$) for this test is less than $\alpha$ (0.05), indicating that the distribution of sentiments changes significantly over time.

On the other hand, when we test each individual sentiment category (negative, neutral, and positive) separately, the results are different. For all sentiment categories the p-value is $1.0$, which is higher than $\alpha$ (0.05), indicating that there is no significant change in the amount of each sentiment expressed over the years. This means there are no significant shifts in these individual sentiments when analyzed on their own.

\begin{table}[htbp]
\centering
\caption{Yearly Growth (\%) and CAGR of Sentiments}
\label{tab:sentiment_growth}
\renewcommand{\arraystretch}{1.2}
\begin{tabular}{rrrr}
\hline
\textbf{Year} & \textbf{Negative (\%)} & \textbf{Neutral (\%)} & \textbf{Positive (\%)} \\
\hline
2020 & -- & -- & -- \\
2021 & 23.45 & 22.94 & 18.07 \\
2022 & 9.18  & 12.68 & 10.68 \\
2023 & 39.63 & 32.60 & 38.70 \\
2024 & 65.38 & 54.91 & 42.99 \\
2025 & 39.41 & 46.25 & 62.65 \\
\hline
\textbf{CAGR$^*$} & 34.11 & 33.00 & 33.34 \\
\hline
\multicolumn{4}{r}{$^*$CGAR = compound annual growth rate} \\
\end{tabular}
\end{table}

Table~\ref{tab:sentiment_growth} presents the year-over-year growth rates and compound annual growth rate (CAGR)~\cite{fernando2023cagr} for negative, neutral, and positive sentiments between 2020 and 2025. The results indicate a steady increase in all sentiment categories over time. Although the annual growth rates fluctuate slightly, a substantial rise is observed particularly between 2023 and 2024. In 2025, positive sentiment shows the highest annual growth (62.65\%), followed by neutral (46.25\%) and negative (39.41\%), highlighting a sharp increase in overall engagement in the later years.

Moreover, for each year (2021–2025), we examine the year-over-year growth of Negative, Neutral, and Positive sentiments and perform pairwise comparisons to determine whether statistically significant differences exist among the sentiment categories. Specifically, we apply the Mann–Whitney U test~\cite{ahmad1996class} and across all comparisons and for every year analyzed, the test yields a p-value of 1.0. These results indicate that no statistically significant differences exist between the growth distributions of the sentiment categories within any given year.

The CAGR values further confirm this long-term upward trend, with negative (34.11\%), neutral (33.00\%), and positive (33.34\%) sentiments growing at very similar average annual rates. This suggests that discussion volume is expanding consistently across all sentiment categories rather than shifting toward a single dominant sentiment.

\begin{table}[htbp]
\centering
\captionsetup{width=\linewidth}
\caption{Linear Regression Trend Analysis of Sentiments}
\label{tab:sentiment_trend}
\renewcommand{\arraystretch}{1.2}
\begin{tabular}{lrrr}
\hline
\textbf{Sentiment} & \textbf{Slope} & \textbf{$R^2$} & \textbf{P-value} \\
\hline
Negative & 3211.71 & 0.8689 & 0.0068 \\
Neutral  & 835.89  & 0.8659 & 0.0071 \\
Positive & 5122.43 & 0.8316 & 0.0113 \\
\hline
\end{tabular}
\end{table}

To statistically validate this increasing trend, we perform a linear regression~\cite{montgomery2012linear, kutner2005applied, chatfield2004timeseries} trend analysis for each sentiment category and present in Table~\ref{tab:sentiment_trend}. The regression results show strong positive slopes for negative ($\beta$ = 3211.71), neutral ($\beta$ = 835.89), and positive ($\beta$ = 5122.43) sentiments, indicating a consistent rise in number of comments over time. The R-squared values (0.8689 for negative, 0.8659 for neutral, and 0.8316 for positive) demonstrate a strong model fit, explaining a large proportion of variance across years. Most importantly, the p-values for all three categories less than $\alpha$ (0.05), confirm that the upward trends are statistically significant.

\subsubsection{\textbf{Evolution of Emotions Over Time}}

\begin{figure}[htbp]
    \centering
    \includegraphics[scale=0.33]{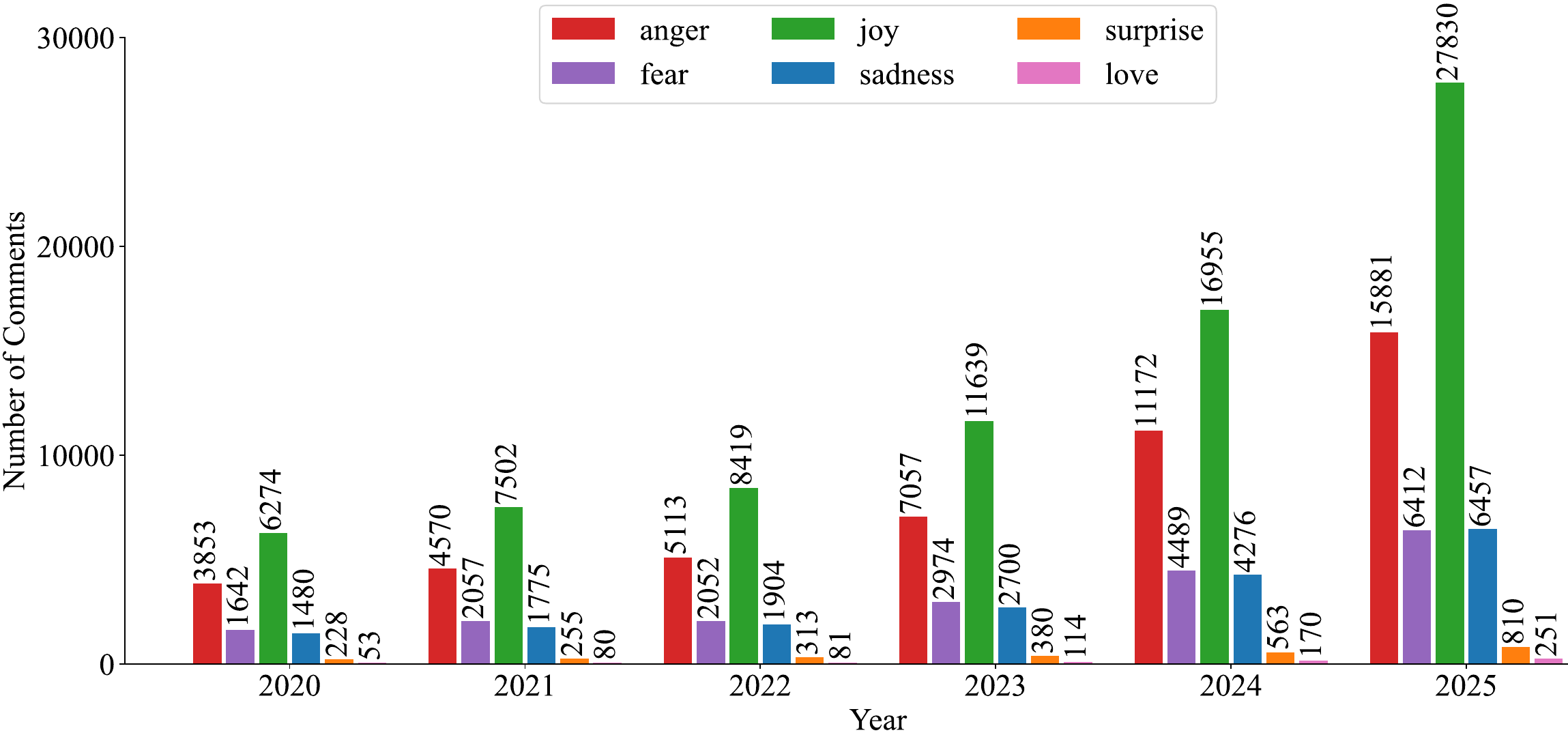}
    \caption{Evolution of Different Emotions in Cybersecurity Discussions on Reddit}
    \label{fig:placeholder56}
\end{figure}

The bar chart in Figure~\ref{fig:placeholder56} illustrates the distribution of emotional reactions across years (2020 to 2025). Overall, there is a clear increase in engagement over time, with the number of comments for each emotion rising steadily each year. Similar to the sentiment evolution, an interesting pattern emerges. Joy consistently outweighs other emotions in all years, while fear, sadness, and anger gradually increase. Love and surprise remain the least expressed emotions across all years.

Again, we perform a Chi-square test~\cite{tallarida1987chi} for the overall emotion distribution, which looks at how the six emotion categories are distributed together across the years. The p-value ($7.32 \times 10^{-20}$) is far below the significance level ($\alpha = 0.05$), indicating a statistically significant change in the distribution of emotions over time.

Conversely, when we test each individual emotion category (anger, fear, joy, love, sadness, and surprise) separately, the results are different. For all emotion categories the p-value is $1.0$, which is higher than $\alpha$ (0.05), indicating that there is no significant change in the amount of each emotion expressed over the years. This means there are no significant shifts in these individual emotions when analyzed on their own.

Table~\ref{tab:emotion_growth} presents the year-over-year growth and CAGR for all emotion categories between 2020 and 2025. The results show a consistent upward trend across all emotions. Although the annual growth rates fluctuate slightly, a substantial increase is observed particularly between 2023 and 2024. In 2025, joy records the highest annual growth (64.14\%), followed by sadness (51.01\%) and fear (42.84\%), indicating a sharp rise in emotional engagement in the later years.

\begin{table}[htbp]
\centering
\caption{Yearly Growth (\%) and CAGR of Emotions}
\label{tab:emotion_growth}
\renewcommand{\arraystretch}{1.2}
\small
\begin{tabular}{rrrrrrr}
\hline
\textbf{Year} 
 & \textbf{Anger} & \textbf{Fear} & \textbf{Joy} & \textbf{Love} & \textbf{Sadness} & \textbf{Surprise} \\
\hline
2020 & -- & -- & -- & -- & -- & -- \\
2021 & 18.61 & 25.27 & 19.57 & 50.94 & 19.93 & 11.84 \\
2022 & 11.88 & -0.24 & 12.22 & 1.25 & 7.27 & 22.75 \\
2023 & 38.02 & 44.93 & 38.25 & 40.74 & 41.81 & 21.41 \\
2024 & 58.31 & 50.94 & 45.67 & 49.12 & 58.37 & 48.16 \\
2025 & 42.15 & 42.84 & 64.14 & 47.65 & 51.01 & 43.87 \\
\hline
\textbf{CAGR$^*$} & 32.74 & 31.32 & 34.71 & 36.48 & 34.26 & 28.86 \\
\hline
\multicolumn{7}{r}{$^*$CGAR = compound annual growth rate} \\
\end{tabular}
\end{table}

For each year (2021–2025), we analyze the year-over-year growth of the six emotion categories and assess whether meaningful differences emerge among them. We conduct pairwise comparisons using the Mann–Whitney U test~\cite{ahmad1996class} for every possible emotion pair within each year. In all cases, the test returns a p-value of 1.0. These findings show that the growth patterns of the emotion categories remain statistically indistinguishable within each year.

The CAGR values further confirm long-term growth across all emotion categories. Love exhibits the highest average annual growth rate (36.48\%), followed by joy (34.71\%) and sadness (34.26\%). Even emotions such as surprise and fear demonstrate strong annual growth above 28.00\%, suggesting that discussions are expanding steadily across both positive and negative emotional dimensions.

\begin{table}[htbp]
\centering
\captionsetup{width=\linewidth}
\caption{Linear Regression Trend Analysis of Emotions}
\label{tab:emotion_trend}
\renewcommand{\arraystretch}{1.2}
\begin{tabular}{lrrr}
\hline
\textbf{Emotion} & \textbf{Slope} & \textbf{$R^2$} & \textbf{P-value} \\
\hline
Anger & 2339.71 & 0.8682 & 0.0068 \\
Fear & 916.23 & 0.8616 & 0.0075 \\
Joy & 3981.69 & 0.8311 & 0.0114 \\
Love & 36.94 & 0.8791 & 0.0057 \\
Sadness & 948.11 & 0.8447 & 0.0096 \\
Surprise & 111.46 & 0.8712 & 0.0065 \\
\hline
\end{tabular}
\end{table}

To statistically validate these trends, we conduct a linear regression analysis and present in Table~\ref{tab:emotion_trend}. All emotions show positive slopes, indicating increasing counts over time. The R-squared values (ranging from 0.8311 to 0.8791) demonstrate strong model fit, and all p-values are below $\alpha$ (0.05), indicate that the upward trends are statistically significant.

Based on the above analysis, we now answer the fourth research question (RQ4) as follows:

\begin{tcolorbox}[
colback=blue!5!white,
colframe=blue!75!black,
width=\textwidth,
boxrule=0.3pt,
arc=1mm,
boxsep=-2pt, left=5pt, right=5pt
]
\textbf{Answer to RQ4:} The cybersecurity discourse evolves significantly from 2020 to 2025. Initially, the focus is on traditional network security and data privacy, with discussions centered around firewalls, VPNs, encryption, and surveillance. As the years progress, the focus shifts toward authentication mechanisms like MFA and SSO, as well as concerns about vulnerabilities and patch management. Moreover, the temporal evaluation shows that the number of sentiments and emotions in each category increases gradually each year.
\end{tcolorbox}

\section{Threats to Validity}
\label{threats}
Our analysis is based solely on Reddit discussions, which may not fully represent the broader population’s perceptions of cybersecurity. Reddit users tend to be more technologically engaged and may differ in awareness and concern compared to users of other social media platforms or the general public. We relied on a predefined set of cybersecurity-related keywords to retrieve relevant discussions. Although this approach helps ensure topical relevance, it may exclude discussions that refer to cybersecurity issues using unconventional or indirect language. 

\textcolor{red}{Our study is also subject to the limitations of VADER and DistilBERT, the tools we have used for sentiment and emotion detection.}
VADER calculates sentiment scores based on the overall sentiment of a sentence. VADER assigns individual sentiment scores to each word and computes an average sentiment score for the entire sentence. This method may struggle with sentences that contain both positive and negative sentiments, as it may fail to properly capture the nuanced context. In such cases, VADER might misclassify the overall sentiment, leading to inaccurate sentiment scores for sentences that express mixed feelings. As a result, this limitation could affect the reliability of our sentiment analysis.

\textcolor{red}{DistilBERT assigns a single emotion label to each comment, although a comment may express multiple emotions. The tool may also misinterpret sarcasm,
technical language, or emotions that depend on the
surrounding discussions. These limitations might have caused some misclassifications and led to the ostensible contradiction discussed in Section~\ref{sec:topicwise-emotion}.}

\textcolor{red}{Text preprocessing may also affect our findings because punctuation, capitalization, and emojis can convey sentiment intensity, emotion, and irony
\cite{hutto2014vader,heath2018orthography,poirier2025read,ghosh20181}. Removing these features may lose useful sentiment and emotion cues, but retaining them does not ensure that models interpret them correctly. Prior studies show that the effects of these features
depend on the model and preprocessing method and that
some tools struggle to interpret emojis~\cite{symeonidis2018comparative,camacho2018role,arreerard2023impact,shoeb2021assessing}.
We have examined any effect of preprocessing in our work by repeating sentiment classification on the original (i.e., prior to preprocessing) content of the same 185,049 comments, retaining punctuation, emojis, and capitalization.}

\begin{table*}[htbp]
\centering
\color{red}
\caption{Sentiments Detected by VADER (when Emojis, Capitalization, and Punctuation in the Comments Are Not Discarded) and Representative Comments}
\label{tab:sentiment_overall_preserved}
\renewcommand{\arraystretch}{1.25}
\begin{tabular}{@{}llrp{8cm}@{}}
\toprule
\multirow{2}{*}{\textbf{Sentiment}}
& \multicolumn{3}{c@{}}{\textbf{Comments}} \\
\cmidrule(l){2-4}

& \textbf{Count}
& \textbf{\%}
& \textbf{Representative Comment} \\
\midrule

Positive
& 102,810
& 55.56
& \threatemoji{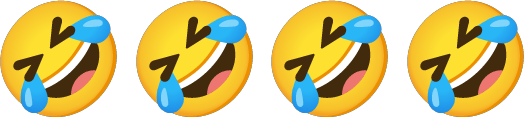} Google Meta and MS is the last to complain about bad for privacy they are the problem. \\
\midrule

Neutral
& 17,408
& 9.41
& Sorry, I've got no interest in your firewall.
\threatemoji{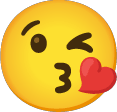} \\
\midrule

Negative
& 64,831
& 35.03
& \threatemoji{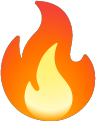} Everyone should use this as default. An actual firewall you can control. \\

\botrule
\end{tabular}
\end{table*}

\textcolor{red}{
We use same VADER analyzer and sentiment thresholds. Table~\ref{tab:sentiment_overall_preserved}
shows the numbers and percentages sentiments detected by VADER in those original comments. A comparison with those in Table~\ref{tab:sentiment_overall} shows that the distribution of detected sentiments remains similar. When punctuation, emojis, and capitalization are retained, the number of comments having positive sentiments decreases by 0.79\% (from 56.35\% to 55.56\%), while the negative and neutral comments increase by 0.72\% (from 34.31\% to 35.03\%) and by 0.08\% (from 9.33\% to 9.41\%), respectively. In each category, the difference is lower than 0.8\% only.
Moreover, the presence of emojis and such can be interpreted to have misled sentiment detection. For example, the comment ``\threatemoji{rofl4} Google Meta and MS is the last to complain about bad for privacy they are the problem'', when fed to VADER in its original form, is categorized to have positive sentiment but the same comment after preprocessing was correctly classified to have a negative sentiment. As it appears, the sarcasm expressed using `laugh' emojis actually misled VADER in this case.} 

\begin{table*}[htbp]
\centering
\color{red}
\caption{Overall Distribution of emotions in the Original Comments Before Preprocessing (i.e., in the Presence of Emojis, Capitalization, and Punctuation)}
\label{tab:emotion_overall_preserved}
\small
\renewcommand{\arraystretch}{1.15}

\begin{tabular}{@{}llrp{8cm}@{}}
\toprule

\multirow{2}{*}{\textbf{Emotion}}
& \multicolumn{3}{c@{}}{\textbf{Comments}} \\
\cmidrule(l){2-4}

& \textbf{Count}
& \textbf{\%}
& \textbf{Representative Comment} \\
\midrule

\textcolor{red}{Joy}
& \textcolor{red}{80,220}
& \textcolor{red}{47.85}
& Yes. One our customers clicked a phishing link last week,
and they’ve have also been through sat training.
I don’t know what to do anymore \threatemoji{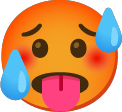} \\
\midrule

\textcolor{red}{Anger}
& \textcolor{red}{47,058}
& \textcolor{red}{28.07}
& Yes \threatemoji{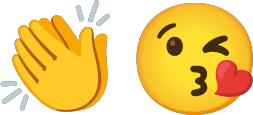} privacy!!!
We need to end surveillance!! \\
\midrule

\textcolor{red}{Fear}
& \textcolor{red}{22,876}
& \textcolor{red}{13.65}
& So weird that your first comment got a bunch of upvotes,
but then you clarify the added privacy issue here you get
down voted... I really don't understand Reddit users
sometimes \threatemoji{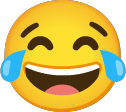} \\
\midrule

\textcolor{red}{Sadness}
& \textcolor{red}{14,383}
& \textcolor{red}{8.58}
& What’s even worse, as someone in tech, it’s literally
the switch of a single button in the admin portal to turn
on mfa. So why won’t they do it? \threatemoji{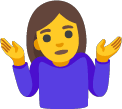}
blame their incompetent IT people. \\
\midrule

\textcolor{red}{Surprise}
& \textcolor{red}{2,439}
& \textcolor{red}{1.45}
& Doesnt snatch mean vagina in american slang
\threatemoji{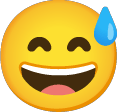}? What were they thinking
with this naming... are they going to talk about
snatch access\& lateral movement to execs?
\threatemoji{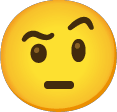}

\par\smallskip
There are times when you can be funny and get away
with it but this is.. real ... real.. stupid. \\
\midrule

\textcolor{red}{Love}
& \textcolor{red}{665}
& \textcolor{red}{0.40}
& Ultimately, we're all targets. Some are hard targets,
some are soft targets. The tendency is for the soft targets
to get hit first.

\par\smallskip
Particularly with \#2, you are a newborn small animal
laying on your back exposing your tender, pink belly
to a ravenously hungry wild animal.

\par\smallskip
Having ``survived'' a couple ransomware attacks in my career,
not having users as local admins at least blunted the
effectiveness of the attack and allowed us to get by
in a ``limp mode'' for a bit while full recovery was made.

\par\smallskip
They're going to burn through your network like a grass fire.
\threatemoji{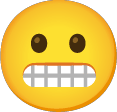} \\

\botrule
\end{tabular}
\end{table*}

\textcolor{red}{Consider the comment,  ``Sorry I've got no interest in your firewall
\threatemoji{kiss}.'' The `kiss' emoji in the original form of the of the comment,  misled VADER to classify the comment as a neutral one while a negative sentiment was correctly detected when VADER is operated on the preprocessed comment that exclude the emoji. 
Similarly, due to the presence of a `fire' emoji, VADER identifies a negative sentiment in the original form of the comment ``\threatemoji{fire} Everyone should use this as default. An actual firewall you can control.'' However, the preprocessed comment is correctly identified neutral.}

\textcolor{red}{
We also operate the same DistilBERT emotion classifier on the original (i.e., retaining emojis and such) comments that VADER labels positive or negative and present the number and percentage of each emotion in Table~\ref{tab:emotion_overall_preserved}. Then we compare these results with those in Table~\ref{tab:emotion_overall} for emotions detected in the preprocessed comments.
As seen in the tables, the order of most prevalent emotions - joy, anger, fear, sadness, surprise, love - is same in both Table~\ref{tab:emotion_overall} and  Table~\ref{tab:emotion_overall_preserved}. Table~\ref{tab:emotion_diff} shows the differences in the percentages of each detected emotion in the preprocessed and original comments. As we see in Table~\ref{tab:emotion_diff}, the differences remain below 1\% for all emotions except for `fear' and `sadness'. 
The identification of fear increases by 1.96\%, while sadness decreases
by 2.50\% only. This implies that preprocessing has not much affected the probable impact of emojis, punctuations, capitalization and such on emotion detection.
}

\begin{table}
\centering
\color{red}
\caption{Differences in the Percentages of Emotions Detected in Preprocessed Comments vs. Original Comments (i.e., Before Preprocessing)}
\label{tab:emotion_diff}
\begin{tabular}{l r r r}
\toprule
\textbf{Detected} & \multicolumn{3}{c}{\textbf{Percentage of Comments Exhibiting Emotion}} \\
\textbf{Emotions} & \textbf{After Preprocessing} & \textbf{Before Preprocessing} &  \textbf{Difference} \\ \hline
Joy & 46.86 & 47.85 & 0.99 \\ \hline
Anger & 28.40 & 28.07 & 0.33 \\ \hline
Fear & 11.69 & 13.65 & 1.96 \\ \hline
Sadness & 11.08 & 8.58 & 2.50 \\ \hline
Surprise & 1.52 & 1.45 & 0.07 \\ \hline 
Love & 0.45 & 0.40 & 0.05 \\ 
\botrule
\end{tabular}
\end{table}

\textcolor{red}{The following examples
show how  DistilBERT's classification of individual comments differ
before and after preprocessing of the comments.}

\begin{itemize}
\color{red}

\item The comment ``Yes. One our customers clicked
a phishing link last week, and they’ve have also
been through sat training. I don’t know what to do
anymore \threatemoji{hot}'' receives a \textit{joy}
label before preprocessing and \textit{sadness}
after preprocessing. Sadness better reflects
the helplessness expressed in the comment.

\item The comment ``Yes \threatemoji{clap-kiss}
privacy!!! We need to end surveillance!!'' receives
an \textit{anger} label before preprocessing and
\textit{joy} after preprocessing. Joy better reflects
the enthusiastic support for privacy expressed
through the words, emojis, and exclamation marks.

\item The comment ``So weird that your first comment
got a bunch of upvotes, but then you clarify the
added privacy issue here you get down voted...
I really don't understand Reddit users sometimes
\threatemoji{laugh}'' receives a \textit{fear} label
before preprocessing and \textit{anger} after
preprocessing. Among the six emotion categories,
anger better reflects the frustration with other
users' reactions.

\item The comment ``What’s even worse, as someone
in tech, it’s literally the switch of a single
button in the admin portal to turn on mfa.
So why won’t they do it? \threatemoji{shrug}
blame their incompetent IT people.'' receives
a \textit{sadness} label before preprocessing and
\textit{anger} after preprocessing. Anger better
reflects the irritation and criticism directed
at the IT staff.

\item The comment ``Doesnt snatch mean vagina in
american slang \threatemoji{grinning-sweat}?
What were they thinking with this naming...
are they going to talk about snatch access\&
lateral movement to execs? \threatemoji{raised-brow}

\par\smallskip
There are times when you can be funny and get away
with it but this is.. real ... real.. stupid.''
receives a \textit{surprise} label before
preprocessing and \textit{anger} after preprocessing.
Although the questions suggest surprise, anger
better reflects the overall criticism and disapproval.

\item The comment ``Ultimately, we're all targets.
Some are hard targets, some are soft targets.
The tendency is for the soft targets to get hit first.

\par\smallskip
Particularly with \#2, you are a newborn small animal
laying on your back exposing your tender, pink belly
to a ravenously hungry wild animal.

\par\smallskip
Having `survived' a couple ransomware attacks in my
career, not having users as local admins at least
blunted the effectiveness of the attack and allowed
us to get by in a `limp mode' for a bit while full
recovery was made.

\par\smallskip
They're going to burn through your network like
a grass fire. \threatemoji{grimace}''
receives a \textit{love} label before preprocessing
and \textit{fear} after preprocessing. Fear better
reflects the warning about vulnerability to
cyberattacks and their consequences.

\end{itemize}

\textcolor{red}{For the above comments, the labels after preprocessing better match the emotions expressed in the text. }
%

\textcolor{red}{
As discussed with examples above, we see that keeping emojis, punctuation, and capitalization does not always help the model identify the sentiment or emotion expressed in a comment, rather their presence often mislead sentiment and emotion detectors as also suggested in some literature~\cite{symeonidis2018comparative,camacho2018role,arreerard2023impact,shoeb2021assessing}. The discussed examples do not either establish that preprocessing improves classification across all comments.
%
However, the overall distribution of detected sentiments and emotions  changes only slightly and individual labels can differ in a very few cases. Thus, preprocessing of the comments have negligible impact on the overall findings of our study. As preprocessing cause some information loss, one may still argue that this is a threat to the validity of our work.}

\textcolor{red}{Finally, our manual validation sample contains an equal number of comments from each subreddit, although the subreddits contribute different numbers of comments to the full dataset. The sample's sentiment and emotion proportions may also differ from those of the full dataset. Therefore, the reported performance reflects the comparison between manual labels and model predictions on the validation sample and may not fully represent model performance across all the comments.}

\section{Conclusion}
\label{conclusion}
In this study, we have analyzed cybersecurity-related discussions on Reddit from 2020 to 2025, and identified most frequent discussion themes, sentiments, and emotions that shape public perceptions of cybersecurity over time. The analysis identifies several core topics, including authentication, data privacy, ransomware, and emerging technologies, with Password \& Authentication Security being the most frequently discussed theme. This topic underscores ongoing concerns about weak passwords, the importance of multi-factor authentication (MFA), and the need for better account protection strategies. Similarly, Fraud \& Financial Scams reflects growing worries about identity theft and credit card fraud, emphasizing the challenges of securing personal financial data.

Sentiment analysis reveals a polarized discourse, with most comments carrying either positive or negative sentiments. Interestingly, extreme emotional expressions are relatively uncommon, with most comments exhibiting weak to moderate sentiment strength. This suggests that while users tend to express strong opinions about cybersecurity issues, the emotional intensity of these responses remains generally moderate over time.

In terms of emotions, joy is the most frequently expressed emotion, followed closely by anger, with significant portions of users showing frustration over security measures and administrative issues. Fear and sadness also appear frequently, reflecting concerns about vulnerabilities and the complexity of cybersecurity concepts. The intensity of emotions varies, with positive emotions like joy and love being expressed with more intensity, while negative emotions like anger and fear are conveyed with moderate strength.

We further demonstrates how the cybersecurity discourse evolves over time. From an early focus on network security and data privacy, the conversation gradually shifts towards more complex concerns, such as authentication mechanisms like MFA, and the growing risks associated with ransomware and emerging technologies. Despite these shifts, the overall sentiment and emotional engagement in the discussions increase each year, with steady growth in both positive and negative emotions. The reasons behind this increase remain unclear, but it likely reflects the ongoing evolution of cybersecurity issues and public awareness.

In future, we plan to extend this study in several ways. Discussions from other social media platforms, such as \textit{X, Facebook,} or online forums, could be analyzed and compared with \textit{Reddit} to examine whether public perceptions of cybersecurity vary across platforms with different audiences and communication styles. Future research could also focus on specific cybersecurity events, such as major data breaches or large-scale ransomware attacks, to better understand how public sentiment and emotions respond to individual incidents over time.

\bmhead{Acknowledgements}
The authors thank Dr. Mostafa Fouda for his valuable comments during the early stage of this work. Especial thanks to Md. Fazle Rabbi and Arifa Islam Champa for their assistance with the manual validations.

\section*{Declarations}

\bmhead{Funding}
The authors did not receive any funding for this work.
\bmhead{Conflict of interest/Competing interests}
The authors declare no competing interests.
\bmhead{Data availability} 
We have made the data and source code used in this study publicly available so that others can reproduce and build on our work~\cite{hasan2026figsharecode}.
\bmhead{Author contribution}
Conceptualization: S M Mahedy Hasan, Minhaz F. Zibran; Methodology: S M Mahedy Hasan; Formal analysis and investigation: S M Mahedy Hasan; Writing -- original draft preparation: S M Mahedy Hasan; Writing -- review and editing: Minhaz F. Zibran; Supervision: Minhaz F. Zibran.

\bibliography{references}

\end{document}